\documentclass[aps,prd,showpacs,superscriptaddress,onecolumn,raggedfooter,raggedbottom]{revtex4}   

\usepackage{amssymb}
\usepackage{amsmath}
\usepackage{amsthm}
\usepackage{soul}
\usepackage{graphicx}
\usepackage{float} 
\usepackage{epstopdf} 
\usepackage{subcaption}
\usepackage{color}
\usepackage{mathrsfs} 
\usepackage{paralist}
\usepackage{comment}

\theoremstyle{definition}

\usepackage{hyperref}
\hypersetup{hidelinks}
\usepackage{soul}

\begin{document}

\title{Soliton Interactions and Bound States in the Quartic Lugiato–Lefever Equation}

\author{Robert J.\ Decker}
\affiliation{Mathematics Department, University of Hartford, 200 Bloomfield Ave., West Hartford, CT 06117, USA}

\author{A.\ Demirkaya}
\affiliation{Mathematics Department, University of Hartford, 200 Bloomfield Ave., West Hartford, CT 06117, USA}

\author{C. Martijn de Sterke}
\affiliation{Institute of Photonics and Optical Science (IPOS), School of Physics, The University of Sydney, NSW 2006, Australia}
\affiliation{ARC Centre of Excellence for Optical Microcombs for Breakthrough Science (COMBS), School of Physics, University of Sydney 2006, Australia}

\author{P.~G.\ Kevrekidis}
\affiliation{Department of Mathematics and Statistics, University of Massachusetts, Amherst, MA 01003-4515, USA}

\author{C. J. Lustri}
\affiliation{School of Mathematics and Statistics, The University of Sydney, NSW 2006, Australia}

\author{Antoine F. J. Runge}
\affiliation{Institute of Photonics and Optical Science (IPOS), School of Physics, The University of Sydney, NSW 2006, Australia}
\affiliation{ARC Centre of Excellence for Optical Microcombs for Breakthrough Science (COMBS), School of Physics, University of Sydney 2006, Australia}

\author{Carlo Silvestri}
\affiliation{Institute of Photonics and Optical Science (IPOS), School of Physics, The University of Sydney, NSW 2006, Australia}
\affiliation{ARC Centre of Excellence for Optical Microcombs for Breakthrough Science (COMBS), School of Physics, University of Sydney 2006, Australia}

\author{G.~A.\ Tsolias}
\affiliation{Department of Mathematics and Statistics, University of Massachusetts,Amherst, MA 01003-4515, USA}

\begin{abstract}
We consider the quartic Lugiato-Lefever equation, which has pulsed solitary wave solutions on a finite background. By investigating the tail properties of these pulses, we characterize their mutual interactions. More specifically, we derive an analytical expression of the interaction force between quartic cavity solitons.
We find that, in contrast to the corresponding conservative system, this driven system permits stable, two-pulse solitonic molecules and we analyze their stability using the associated spectra. Having explored these fundamental two-pulse building blocks, we extend our analysis to three- and four-pulse states, demonstrating how their properties can be understood on the basis of the two-pulse analysis. Lastly, we examine Gaussian initial conditions, illustrating through direct numerical simulations that these can evolve into a wide range of multi-soliton configurations. Yet, the understanding of the fundamental two-particle building
block can still be leveraged to characterize these more complex states and their stability.
\end{abstract}

\maketitle

\section{Introduction} 
Understanding the formation and properties of optical frequency combs, which have applications as diverse as finding exoplanets, environment sensing, microscopy, and optical clocks \cite{Fortier_2019,Diddams},  requires an understanding of nonlinear phenomena in externally driven ring cavities. Of particular interest are the formation and properties of cavity solitons (CSs), and their mutual interactions, as these are central to the formation of soliton molecules and crystals \cite{Cole_2017,Karpov_2019}. Soliton molecules can be considered to be bound states between individual CSs, whereas in perfect soliton crystals CSs fill the cavity uniformly. The principal tool for the theoretical and numerical study of CSs is the Lugiato-Lefever equation (LLE), a driven, nonlinear partial differential equation~\cite{LLE_1987}. One of the terms in the LLE represents the effect of dispersion, describing how the propagation constant of linear waves depends on the (temporal) frequency. In most investigations this relationship is taken to be quadratic, as this corresponds to the lowest order nontrivial term in the associated Taylor expansion. The CS solutions to the LLE with quadratic dispersion are fairly well-understood \cite{ParraRivas_2021}. There have, however, also been more recent investigations of the properties of CSs in the presence of quartic dispersion, in which the propagation constant around a reference frequency depends on the $4^{\rm th}$ power of the frequency difference \cite{Bao_2017,Taheri_2019,Silvestri:25,Panda_2026}. 

Quartic CSs have intriguing properties, many of which stem from the fact that they exhibit oscillatory tails, i.e., they decay exponentially with a complex coefficient~\cite{Parra-Rivas:22}, a property which they share with their conservative, i.e., not externally driven, counterparts \cite{Zeng_2022,Qiang_2024}. This should be contrasted with the properties of solitons in the presence of quadratic dispersion~\cite{ParraRivas2014}. In the conservative case these take the shape of a hyperbolic secant, and therefore do not exhibit oscillations. Even though quadratic CSs may exhibit oscillatory tails, these are induced by the cavity environment and tend to be weaker than for quartic CSs~\cite{Parra_Rivas_PRE}. 

Soliton molecules and soliton crystals form thanks to the mutual interaction between CSs, an interaction that is mediated by the tails~\cite{Parra-Rivas_soliton_interaction}. Our understanding of these tails thus naturally allows an investigation of soliton molecules. Here we report such an investigation. 
{Starting from single CSs, we unveil the properties of bound states of two CSs,
adapting the method of~\cite{Manton:1979kf} associated with the flux
of momentum, i.e., the so-called Manton
method, to the 
damped-driven system considered herein.
We confirm that such a perspective enables a 
quantitatively accurate approximation, especially so in the
asymptotic regime of larger CS separation.}
To the best of our knowledge, this type of methodology has not been previously
used in the realm of the LLE. 
Nevertheless, the interactions of cavity solitons in the Lugiato--Lefever
equation have been investigated through several complementary
approaches. These include variational interaction potentials
\cite{Parra-Rivas_soliton_interaction}, dissipative
collective-coordinate reductions \cite{Saha_2019_Variational},
and asymptotic interaction laws obtained by projecting
the weak overlap of neighboring solitons onto the adjoint
translational mode
\cite{Vladimirov_2018_Cherenkov,Vladimirov_2021_FOD,
Leshem}.
We then use the obtained interactions as building blocks for the understanding of molecules consisting of arbitrary numbers of solitons. We find that, depending on the details of the initial conditions, a group of solitons can vanish entirely, partly merge or change their mutual distance. The properties of pairs of CSs shed light on the resulting dynamical states.

Our presentation herein is structured as follows. In Section II, we present the quartic LLE model and its theoretical properties. More specifically,
we analyze the tail properties of
a single solitary wave, as well as present the calculation of the force between two adjacent solitary waves. In Section III, we supplement these theoretical considerations with numerical results for representative parameter values, providing both existence and stability features of one- and two-soliton states. Lastly, within Section~ III, dynamical evolution numerical experiments are used to corroborate the theoretical ideas and to showcase the attracting nature of several of the  configurations that we examine. Section IV concludes the paper, summarizing the main findings and presenting a number of directions for future consideration. Appendix A briefly generalizes the spatial tail properties for arbitrary dispersive order.

\section{Quartic LLE Model}
We consider the (driven--damped) quartic Lugiato--Lefever equation (LLE) on a periodic domain~\cite{Taheri_2019,Silvestri:25}
\[
x\in[-L,L),\qquad u(x+2L,t)=u(x,t),
\]
\begin{equation}
\label{eq:lle}
u_t = -(1+i\Delta)\,u + i|u|^2u + \sigma\, i\,\partial_x^{4}u + S,
\end{equation}
where $\Delta\in\mathbb{R}$ is the detuning, $S\in\mathbb{C}$ is the (spatially and temporally uniform) pump, and $\sigma\in\{+1,-1\}$ is the sign of the quartic dispersion coefficient in our normalization, which we select to be $\sigma=-1$ here. Equation \eqref{eq:lle} is the time-dependent PDE whose steady states $U(x)$ satisfy
\begin{equation}
\label{eq:llestatic}
0 = -(1+i\Delta)\,U + i|U|^2U + \sigma\, i\,\partial_x^{4}U + S.
\end{equation}

\subsection{Tail linearization about a homogeneous equilibrium}
\begin{figure}[H]
\centering
\includegraphics[width=0.75\textwidth]{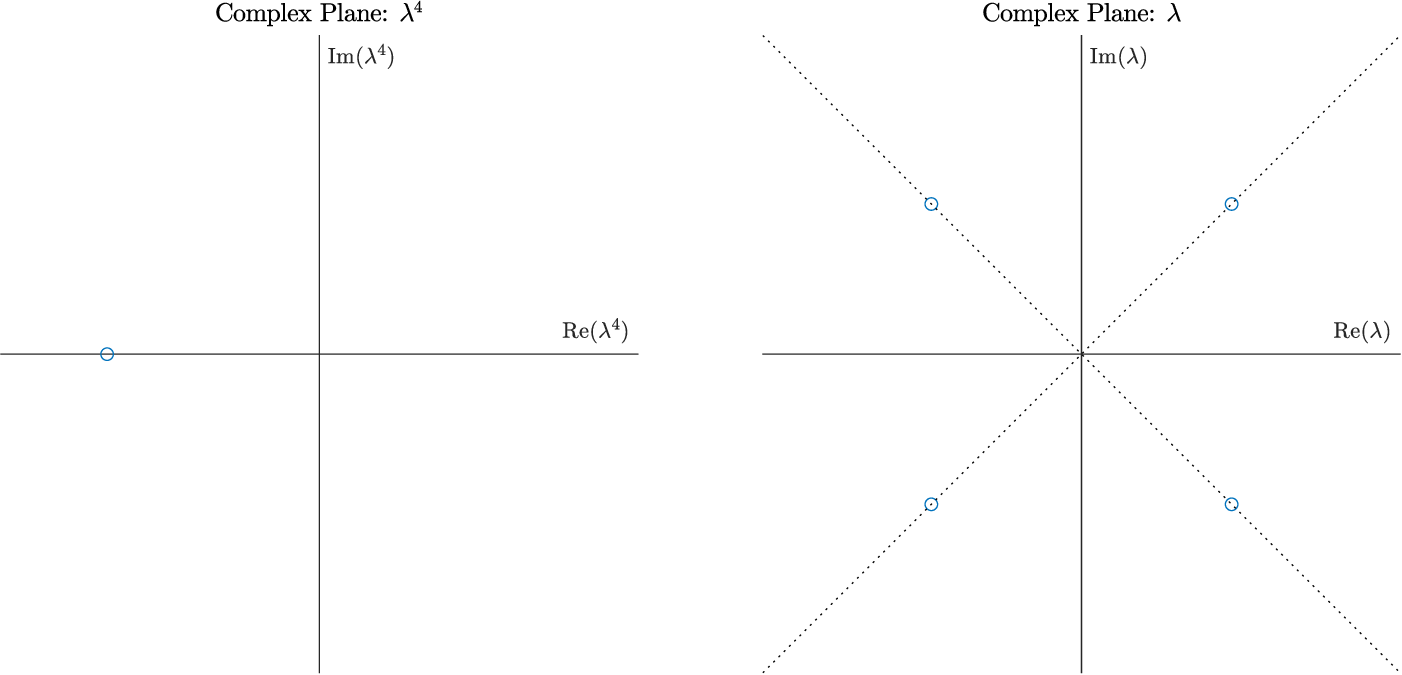}
\caption{Spatial eigenvalues for $\sigma=-1$ and $|u_0|=1$
(equivalently, $|S|^2=1+(\Delta-1)^2$), with $\Delta>2$.
In this case, the two branches of $\lambda^4$ coincide at
the negative real value $\lambda^4=-(\Delta-2)$ (left panel).
The corresponding spatial eigenvalues $\lambda$ lie exactly
on the diagonals $\operatorname{Im}(\lambda)=
\pm\operatorname{Re}(\lambda)$ of the complex $\lambda$-plane
(right panel), forming four distinct points, each of
algebraic multiplicity two.}
\label{fig:eigen1}
\end{figure}

\begin{figure}[H]
\centering
\includegraphics[width=0.75\textwidth]{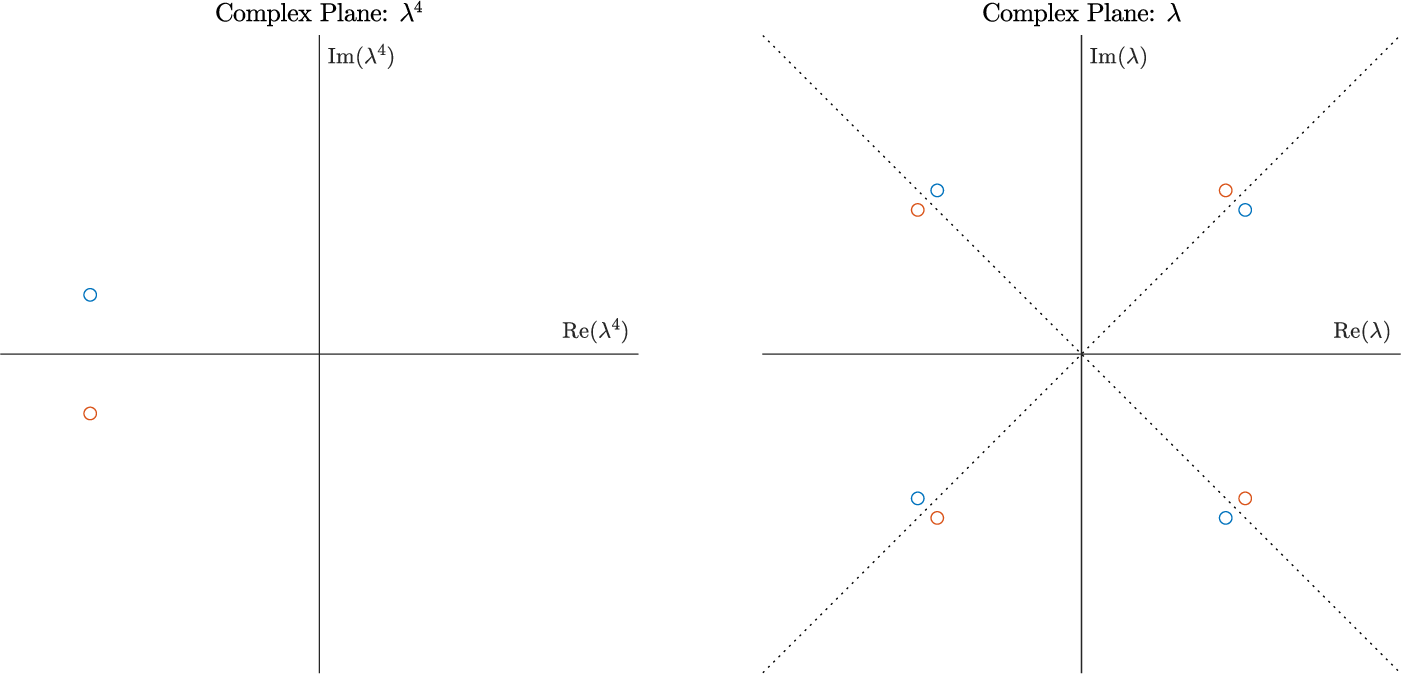}
\caption{For $|u_0|<1$ (i.e., $|S|^2<1+(\Delta-1)^2$ on the lower
  homogeneous branch), $\lambda^4$ splits into a complex-conjugate pair with
  negative real parts and small imaginary parts. Consequently, the
  $\lambda$'s split into pairs that lie symmetrically with respect to the
  diagonals of the complex plane. }
\label{fig:eigen2}
\end{figure}

Let $u_0$ be a homogeneous equilibrium solving Eq.~(\ref{eq:llestatic})
\begin{equation}
0=-(1+i\Delta)u_0+i|u_0|^2u_0+S.
\label{eq:cw}
\end{equation}
{\color{black}
For $\Delta>\sqrt{3}$, Eq.~(3) can have up to three solutions for a given
  $S$; throughout this work $u_0$ denotes the lowest-intensity one, on which
  the cavity solitons considered here reside (e.g.\ $|u_0|^2\approx0.0906$
  for $\Delta=20$, $S=6$). 
}
To obtain solitary-wave tails, set $u(x)=u_0+\varepsilon\eta(x)$ in the \emph{steady} equation ($u_t=0$) and retain $O(\varepsilon)$:
\begin{equation}
\sigma\, \eta_{xxxx}
+\Big(i-\Delta+\,2|u_0|^2\Big)\eta
+\,u_0^2\,\eta^\ast
=0.
\label{eq:lin_eta}
\end{equation}
As both $\eta$ and its complex conjugate $\eta^*$ appear in the equation, the tail ansatz $\eta(x) \sim e^{ \lambda x}$ does not work because the terms $e^{ \lambda x}$ and $e^{ {\lambda^*} x}$ in the last equation do not simplify. Imposing the ansatz
\( \eta(x) = A e^{ \lambda x} + B^\ast e^{ \lambda^{\ast} x}\), instead, yields
\begin{equation}
\sigma\, A\lambda^4 e^{ \lambda x} +
\sigma\, B^\ast{\lambda^\ast}^4 e^{ \lambda^\ast x}
+\Big(i-\Delta+\,2|u_0|^2\Big)\left(A e^{ \lambda x} + B^\ast e^{ \lambda^{\ast} x}\right)
+\,u_0^2\,\left(A^\ast e^{ \lambda^\ast x} + B e^{ \lambda x}\right)
=0.
\end{equation}
Collecting the corresponding $e^{ \lambda x}$ and $e^{ {\lambda^*} x}$ terms together, results in the homogeneous system:
\begin{equation}
\left\{ \begin{aligned}
\Big(\sigma\lambda^4 +i-\Delta+\,2|u_0|^2\Big)A +\,u_0^2\, B=0, \\
{u_0^2}^\ast \, A  +\Big(\sigma{\lambda}^4 -i-\Delta+\,2|u_0|^2\Big)B=0. \end{aligned}
\right.
\end{equation}
For nontrivial solutions the determinant of this system needs to be zero, which, in turn, yields
\begin{equation}
\lambda^4 = \frac{\Delta-2|u_0|^2 \pm i \sqrt{1-\left|u_0 \right|^4}}{\sigma}.
\label{eq:lambda4}
\end{equation}
Some  examples of the behavior of the eigenvalues \(\lambda\), for \(\sigma = -1\), are presented in Figures \ref{fig:eigen1} and \ref{fig:eigen2}. 

{Figure~\ref{fig:eigen1} corresponds to $|u_0|=1$, occurring when \( |S|^2 = 1+(\Delta-1)^2\), where for a negative $\lambda^4$ (assuming $\Delta>2$), the spatial eigenvalues yield a quartet along the diagonal and reverse diagonal of the complex $\lambda$-plane.}
On the other hand, Fig.~ \ref{fig:eigen2} presents the case of $|u_0|<1$, occurring on the lower branch for \( |S|^2 < 1+(\Delta-1)^2\), where the eigenvalues come in two quartets one with a larger and one with a smaller real part. In principle, both of these contribute to the decay, although if their real parts differ significantly, the one decaying slower ultimately dominates the observed phenomenology. It is worthwhile to add here that the full set of corresponding eigenvalue scenarios was presented in~\cite{Parra-Rivas:22}. Our emphasis here, in comparison to that work, is in establishing the systematic connection of these spatial eigenvalues with the nature of the pulse tail. One can similarly treat the case of $|u_0|>1$, associated with the scenario where \( |S|^2 > 1+(\Delta-1)^2\).

Based on Eq.~(\ref{eq:lambda4}), the eigenvalues have the general form
\[
\lambda = \pm r\pm i k \quad  \text{and} \quad \lambda = \pm k\pm i r\quad,
\]
where 

\[
r = \sqrt[8]{\left(\Delta-2|u_0|^2\right)^2 + 1-\left|u_0 \right|^4} \;
\sin{\left( \frac{\pi}{4}+\frac{1}{4} \arctan{\left(\frac{\sqrt{1-\left|u_0 \right|^4}}{\Delta-2|u_0|^2}\right)} \right)},
\]
\[
k = \sqrt[8]{\left(\Delta-2|u_0|^2\right)^2 + 1-\left|u_0 \right|^4} \;
\cos{\left( \frac{\pi}{4}+\frac{1}{4} \arctan{\left(\frac{\sqrt{1-\left|u_0 \right|^4}}{\Delta-2|u_0|^2}\right)} \right)}.
\]

{
These expressions hold for $\sigma=-1$, $|u_0|<1$ and $\Delta>2|u_0|^2$, which ensure that $\sqrt{1-|u_0|^4}$ is real and that the principal branch of the arctangent applies; all parameter values used in this work satisfy these conditions.
}

Without loss of generality, set
\[A = i u_0^2 C,\]
and then
\[B = -i \Big(\sigma\lambda^4 + i -\Delta+\,2|u_0|^2\Big)  C = \left(1 \pm  \sqrt{1-\left|u_0\right|^4}\right) C.\]
The most general tail solution can then be written as
\begin{equation}
    \eta(x) = i u_0^2 C e^{ \lambda x} + \left( 1 \pm \sqrt{1-\left|u_0\right|^4}\right) C^\ast  e^{ \lambda^\ast x},
\end{equation}
where the sign in front of the square root depends on the eigenvalues used.

\begin{figure}[H]
\centering
\begin{subfigure}[t]{0.48\textwidth}
\centering\includegraphics[width=0.9\linewidth]{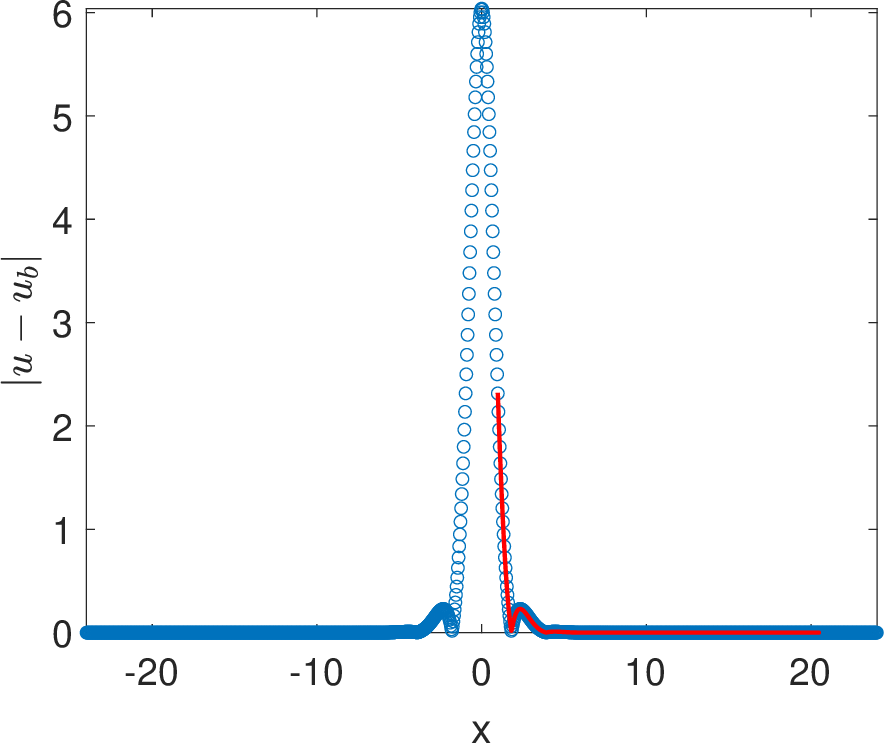}
\caption{Linear Plot of $|u-u_b|$}
\end{subfigure}\hfill
\begin{subfigure}[t]{0.48\textwidth}
\centering\includegraphics[width=0.9\linewidth]{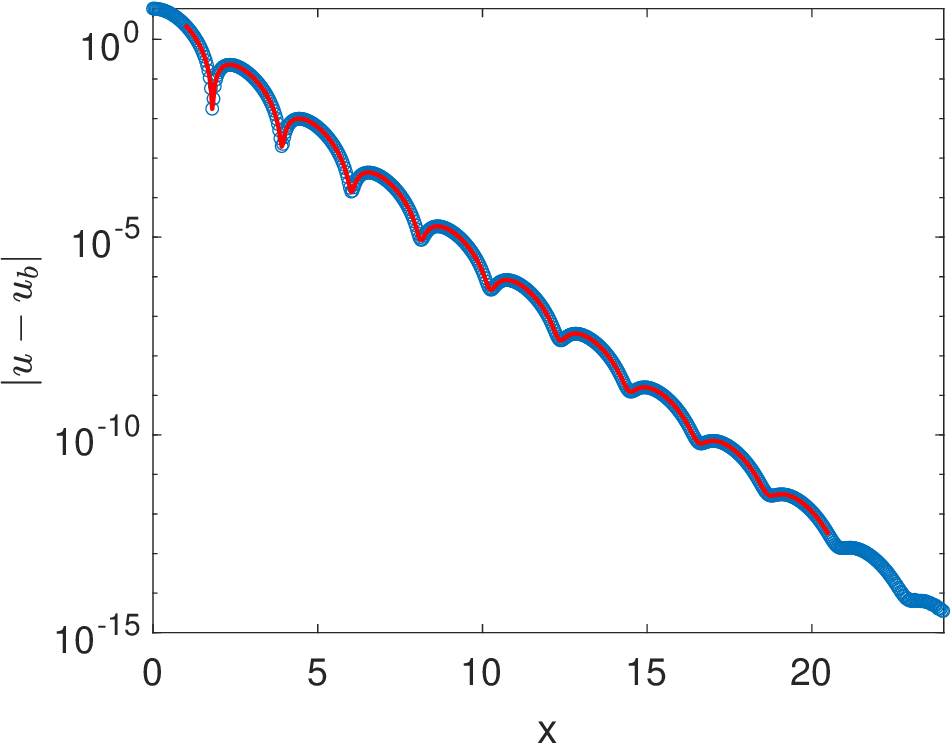}
\caption{Semilog Plot of $|u-u_b|$.}
\end{subfigure}
\caption{The single cavity soliton for $S=6$ and $\Delta=20$ (blue circles) is shown along with an approximation of the linear tail (solid red) {for
which both of the (proximal, in this parametric scenario) spatial
decay rates have been used.} }
\label{fig:ModFit_LogModFit}
\end{figure}

Of course, we are interested in decaying solutions, so we need to choose eigenvalues with negative real part. It can be shown that the two tail solutions are then given by
\begin{equation}
    \eta_1(x) = C_1 \left( i u_0^2 e^{ i ( k x +\theta_1) } + \left( 1 + \sqrt{1-\left|u_0\right|^4}\right) e^{ -i ( k x +\theta_1) }\right)  e^{ -r x},
\label{eq:tail_1}
\end{equation}
and
\begin{equation}
    \eta_2(x) = C_2 \left(\left( 1 + \sqrt{1-\left|u_0\right|^4}\right) e^{ i ( r x +\theta_2) } + i u_0^2 e^{ -i ( r x +\theta_2) }\right)  e^{ -k x},
    \label{eq:tail_2}
\end{equation}
producing exponentially decaying tails (associated with a fixed point that is a stable spiral in space). {In Fig.~ \ref{fig:ModFit_LogModFit} we show an example of a single soliton (numerical solution to Eq. (\ref{eq:llestatic})) along with its tail approximation as given above for both linear and logarithmic $y$-axes.} {For this case $r=1.51104$ and $k=1.47357$.} {A linear least-squares fit of Eqs.~\eqref{eq:tail_1}--\eqref{eq:tail_2} to the numerical soliton on $5\le x\le22$, weighted by $e^{kx}$, gives $C_1=2.8172$, $\theta_1=4.3591$, $C_2=2.7307$ and $\theta_2=-0.3368$, with a relative residual of $3.4\times10^{-4}$. When the two decay exponents are also left free, the fit returns $-1.51101+1.47363\,i$ and $-1.47354-1.51102\,i$, within $10^{-4}$ of $-r+ik$ and $-k-ir$, and the ratios of the amplitudes of the two exponentials of each mode, $22.28$ and $21.63$, agree within $2\%$ with the value $\big(1+\sqrt{1-|u_0|^4}\big)/|u_0|^2=22.03$ implied by Eqs.~\eqref{eq:tail_1}--\eqref{eq:tail_2}. A fit with a single, freely chosen mode, by contrast, leaves a relative residual of $0.13$, and its exponent $-1.48317+1.50099\,i$ is not a solution of Eq.~\eqref{eq:lambda4}: both modes are needed to fully describe the tail.} The small difference between $r$ and $k$ causes the contrast between the local minima and maxima in the tail to decrease when moving away from the central maximum. {In contrast, quadratic CSs exhibit monotonic tails over most of the parameter space and {strong} oscillatory tails only for $\Delta<2$~\cite{ParraRivas2014,Parra-Rivas_soliton_interaction}. This distinction has important physical implications, as monotonic tails prevent the formation of soliton molecules and instead produce only a slow drift of the CSs~\cite{Leshem}.} We note in passing that in the Appendix A we generalize the relevant result to arbitrary order $\kappa$ of the leading dispersive term. 

\subsection{Manton Calculation for the Force Between a Solitonic Pair}\label{sec:Manton}
 We now proceed to compute the force between two solitons as the rate at which momentum starts to flow into the right half-line when two single solitons are placed on the same background. The calculation proceeds in four conceptual steps: the time derivative of the momentum on an interval (Section~\ref{sec:momentum}); the time derivative of the two-soliton configuration (Section~\ref{sec:two-soliton}); the boundary term of the momentum balance at the midpoint (Section~\ref{sec:boundary}); and its integral term (Section~\ref{sec:boundary}), which, once the tails of the single soliton are inserted, leads to a closed formula for the force (Section~\ref{sec:together}). 

\subsubsection{Momentum and its time derivative}\label{sec:momentum}

We define the momentum density of the LLE system as:
\begin{equation}
p(x,t)=\Im\big(u^\ast u_x\big),
\label{eq:pdens}
\end{equation}
and the associated total momentum within the
interval $[x_1,x_2]$ as:
\begin{equation}
P_{[x_1,x_2]}(t)=\int_{x_1}^{x_2}\Im\big(u^\ast u_x\big)\,dx .
\label{eq:Pint}
\end{equation}
Differentiating Eq.~\eqref{eq:Pint} in time, we obtain
\begin{equation}
\begin{aligned}
\frac{d}{dt}P_{[x_1,x_2]}(t)&=\frac{d}{dt}\int_{x_1}^{x_2}\Im\big(u^\ast u_x\big)\,dx
=\int_{x_1}^{x_2}\Im\big(u^\ast_t\,u_x+u^\ast\,u_{xt}\big)\,dx\\
&=\Big[\Im\big(u^\ast u_t\big)\Big]_{x_1}^{x_2}+2\int_{x_1}^{x_2}\Im\big(u^\ast_t\,u_x\big)\,dx ,
\end{aligned}
\label{eq:dPdt}
\end{equation}
where the last step follows by integrating the second term by parts.
If we restrict our consideration to the
interval $[0,\infty)$, then the
force will follow from Eq.~\eqref{eq:dPdt} on the right half-line $[0,\infty)$, by separately evaluating the boundary and integral terms.

\subsubsection{The two-soliton configuration}\label{sec:two-soliton}

We consider first a single soliton centered at $x=0$,
\begin{equation}
u=u_s=u_0+\zeta ,
\label{eq:onesol}
\end{equation}
and then two solitons centered at $x=-x_c$ and $x=x_c$, i.e.\ separated by $\Delta x=2x_c$,
\begin{equation}
u=u_0+\zeta_L+\zeta_R ,
\label{eq:twosol}
\end{equation}
where
\begin{equation}
\zeta_L{(x)}=\zeta(x+x_c),\qquad \zeta_R{(x)}=\zeta(x-x_c).
\label{eq:zetaLR}
\end{equation}


The model, Eq.~\eqref{eq:lle}, reads
\begin{equation}
u_t=-(1+i\Delta)\,u+i|u|^2u+\sigma\, i\,\partial_x^{4}u+S=\mathcal{N}[u],
\label{eq:Nop}
\end{equation}
with
\begin{equation}
\mathcal{N}[u_0]=0,\qquad \mathcal{N}[u_0+\zeta]=\mathcal{N}[u_0+\zeta_L]=\mathcal{N}[u_0+\zeta_R]=0 .
\label{eq:Nsteady}
\end{equation}
For the pair~\eqref{eq:twosol}, we have
\begin{equation}
\begin{aligned}
u_t&=\mathcal{N}[u_0+\zeta_L+\zeta_R]=\mathcal{N}[u_0+\zeta_L+u_0+\zeta_R-u_0]\\
&=\mathcal{N}[u_0+\zeta_L]+\mathcal{N}[u_0+\zeta_R]-\mathcal{N}[u_0]\\
&\quad+i\Big(|u_0+\zeta_L+\zeta_R|^2(u_0+\zeta_L+\zeta_R)-|u_0+\zeta_L|^2(u_0+\zeta_L)\\
&\qquad\quad-|u_0+\zeta_R|^2(u_0+\zeta_R)+|u_0|^2u_0\Big),
\end{aligned}
\label{eq:ut_split}
\end{equation}
since all terms of $\mathcal{N}$ except the cubic one are linear in $u$ or constant. By Eq.~\eqref{eq:Nsteady}, the first three terms vanish and, expanding the cubic ones, we obtain
\begin{equation}
u_t(x,0)=i\Big(2u_0\big(\zeta_L\zeta_R^\ast+\zeta_L^\ast\zeta_R\big)+2u_0^\ast\zeta_L\zeta_R+\zeta_R^2\zeta_L^\ast+2|\zeta_R|^2\zeta_L+\zeta_L^2\zeta_R^\ast+2|\zeta_L|^2\zeta_R\Big).
\label{eq:ut_cross}
\end{equation}

\subsubsection{The boundary term at the midpoint and the integral term}\label{sec:boundary}

Consider now the boundary term of Eq.~\eqref{eq:dPdt} for $[x_1,x_2]=[0,\infty)$,
\begin{equation}
\Big[\Im\big(u^\ast u_t\big)\Big]_0^{\infty}.
\label{eq:bterm}
\end{equation}
As $x\to\infty$, $u^\ast\to u_0^\ast$ and $u_t(x,0)\to0$, since $\zeta_L\to0$ and $\zeta_R\to0$. It follows that
\begin{equation}
\big(u^\ast u_t\big)\big|_{x\to\infty}=0 .
\label{eq:binf}
\end{equation}
At $x=0$, and suppressing the temporal dependence for
notational simplicity, $u(0)=u_0+\zeta_L(0)+\zeta_R(0)=u_0+\zeta(x_c)+\zeta(-x_c)=u_0+2\zeta(x_c)$, since $\zeta$ is even.
From Eq.~\eqref{eq:ut_cross}, we then obtain
\begin{equation}
\begin{aligned}
u_t(0,0)
=i\Big(4u_0|\zeta(x_c)|^2+2u_0^\ast\zeta^2(x_c)+6|\zeta(x_c)|^2\zeta(x_c)\Big).
\end{aligned}
\label{eq:ut_mid}
\end{equation}
Accordingly, we obtain
\begin{equation}
\begin{aligned}
\big(u^\ast u_t\big)\big|_{x=0}
=i\Big(4|u_0|^2|\zeta(x_c)|^2+2u_0^{\ast2}\zeta^2(x_c)+10\,u_0^\ast|\zeta(x_c)|^2\zeta(x_c)+8\,u_0|\zeta(x_c)|^2\zeta^\ast(x_c)+12|\zeta(x_c)|^4\Big).
\end{aligned}
\label{eq:b0}
\end{equation}
Since $\zeta(x_c)$ is the tail of the single soliton at distance $x_c$ from its center, it is small, and we keep only the terms quadratic in it. By Eqs.~\eqref{eq:binf} and~\eqref{eq:b0},
\begin{equation}
\begin{aligned}
\Big[\Im\big(u^\ast u_t\big)\Big]_0^{\infty}
&=-\Im\Big(i\big(4|u_0|^2|\zeta(x_c)|^2+2u_0^{\ast2}\zeta^2(x_c)+O(|\zeta(x_c)|^3)\big)\Big)\\
&=-2|u_0|^2|\zeta(x_c)|^2-4\big(\Re(u_0^\ast\zeta(x_c))\big)^2+O(|\zeta(x_c)|^3),
\end{aligned}
\label{eq:bterm_result}
\end{equation}
where we used $\Im(iz)=\Re z$ and $4(\Re z)^2=2\Re(z^2)+2|z|^2$ with $z=u_0^\ast\zeta(x_c)$.


Next, consider the integral term of Eq.~\eqref{eq:dPdt},
\begin{equation}
2\int_0^{\infty}\Im\big(u^\ast_t\,u_x\big)\,dx .
\label{eq:intterm}
\end{equation}
On $[0,\infty)$, $\zeta_L(x)=\zeta(x+x_c)$ is the tail of the left soliton at distance $x+x_c\ge x_c$ from its center: it is of order $|\zeta(x_c)|$ at the midpoint and of order $|\zeta(x_c)|^2$ at the center of the right soliton, $x=x_c$. In contrast, $\zeta_R$ is not small there. We write
\begin{equation}
u=u_0+\zeta_L+\zeta_R=u_R+\zeta_L ,
\label{eq:uR}
\end{equation}
where $u_R=u_s(x-x_c)$ is the full right soliton. Then,
returning to Eq.~\eqref{eq:ut_split}
and using
Eq.~\eqref{eq:Nsteady}, the first three terms vanish and, expanding the cubic ones, we obtain
\begin{equation}
u_t(x,0)=i\Big(2\big(|u_R|^2-|u_0|^2\big)\zeta_L+\big(u_R^2-u_0^2\big)\zeta_L^\ast+2\big(u_R-u_0\big)|\zeta_L|^2+\big(u_R^\ast-u_0^\ast\big)\zeta_L^2\Big),
\label{eq:ut_crossR}
\end{equation}
which holds at $t=0$.
Also,
\begin{equation}
u_x=u_{R,x}+\zeta_{L,x} .
\label{eq:ux_split}
\end{equation}
Then, using Eq.~\eqref{eq:ut_crossR},
\begin{equation}
\begin{aligned}
\Im\big(u^\ast_t\,u_x\big)&=\Im\Big(-i\Big(2\big(|u_R|^2-|u_0|^2\big)\zeta_L+\big(u_R^2-u_0^2\big)\zeta_L^\ast+2\big(u_R-u_0\big)|\zeta_L|^2+\big(u_R^\ast-u_0^\ast\big)\zeta_L^2\Big)^\ast u_x\Big)\\
&=-\Re\Big(\Big(2\big(|u_R|^2-|u_0|^2\big)\zeta_L+\big(u_R^2-u_0^2\big)\zeta_L^\ast+2\big(u_R-u_0\big)|\zeta_L|^2+\big(u_R^\ast-u_0^\ast\big)\zeta_L^2\Big)\,u_x^\ast\Big)\\
&=-\Re\Big(2\big(|u_R|^2-|u_0|^2\big)\zeta_L\,u_x^\ast+\big(u_R^2-u_0^2\big)\zeta_L^\ast\,u_x^\ast+2\big(u_R-u_0\big)|\zeta_L|^2\,u_x^\ast+\big(u_R^\ast-u_0^\ast\big)\zeta_L^2\,u_x^\ast\Big)\\
&=-\Re\Big(2\big(|u_R|^2-|u_0|^2\big)\zeta_L\,u_{R,x}^\ast+\big(u_R^2-u_0^2\big)\zeta_L^\ast\,u_{R,x}^\ast\Big)\\
&\quad-\Re\Big(2\big(|u_R|^2-|u_0|^2\big)\zeta_L\,\zeta_{L,x}^\ast+\big(u_R^2-u_0^2\big)\zeta_L^\ast\,\zeta_{L,x}^\ast\\
&\qquad\qquad+2\big(u_R-u_0\big)|\zeta_L|^2\,u_{R,x}^\ast+\big(u_R^\ast-u_0^\ast\big)\zeta_L^2\,u_{R,x}^\ast\Big)\\
&\quad-\Re\Big(2\big(u_R-u_0\big)|\zeta_L|^2\,\zeta_{L,x}^\ast+\big(u_R^\ast-u_0^\ast\big)\zeta_L^2\,\zeta_{L,x}^\ast\Big),
\end{aligned}
\label{eq:Im_utux}
\end{equation}
using $\Im(-iz)=-\Re z$ and $\Re(z^\ast)=\Re z$, and, in the last step, Eq.~\eqref{eq:ux_split}; the three groups of the last step are of first, second and third order in $\zeta_L$.
Since $\zeta_L$ is small on $[0,\infty)$, we keep only the terms of first order in $\zeta_L$, as in the technique of~\cite{Manton:1979kf}, which is based on the leading-order bilinear contributions:
\begin{equation}
\Im\big(u^\ast_t\,u_x\big)=-\Re\Big(2\big(|u_R|^2-|u_0|^2\big)\zeta_L\,u_{R,x}^\ast+\big(u_R^2-u_0^2\big)\zeta_L^\ast\,u_{R,x}^\ast\Big)+O(|\zeta_L|^2).
\label{eq:Im_utux_lin}
\end{equation}
Using $\Re(z^\ast)=\Re z$ in the second term,
\begin{equation}
\Im\big(u^\ast_t\,u_x\big)=-\Re\big(\zeta_L\,G_R\big)+O(|\zeta_L|^2),\qquad
G_R=2\big(|u_R|^2-|u_0|^2\big)\,u_{R,x}^\ast+\big(u_R^{\ast2}-u_0^{\ast2}\big)\,u_{R,x},
\label{eq:ReZetaG}
\end{equation}
where $G_R$ depends on the right soliton only. We define $G$ as the same expression for {a} soliton centered at $x=0$,
\begin{equation}
G=2\big(|u_s|^2-|u_0|^2\big)\,u_{s,x}^\ast+\big(u_s^{\ast2}-u_0^{\ast2}\big)\,u_{s,x},
\label{eq:Gdef}
\end{equation}
so that, since $u_R(x)=u_s(x-x_c)$, $G_R(x)=G(x-x_c)$.
Notice again the slight abuse of notation in suppressing the
temporal dependence.
Now, substituting back into the integral term:
\begin{equation}
\begin{aligned}
2\int_0^{\infty}\Im\big(u^\ast_t\,u_x\big)\,dx
&=-2\int_0^{\infty}\Re\big(G_R(x)\,\zeta_L(x)\big)\,dx+\int_0^{\infty}O(|\zeta_L|^2)\,dx\\
&=-2\int_0^{\infty}\Re\big(G(x-x_c)\,\zeta(x+x_c)\big)\,dx+\int_0^{\infty}O(|\zeta_L|^2)\,dx\\
&=-2\int_{-x_c}^{\infty}\Re\big(G(x)\,\zeta(x+2x_c)\big)\,dx+\int_0^{\infty}O(|\zeta_L|^2)\,dx\\
&=-2\int_{-x_c}^{\infty}\Re\big(G(x)\,\zeta(x+2x_c)\big)\,dx+O(|\zeta(x_c)|^3),
\end{aligned}
\label{eq:intterm_G}
\end{equation}
where the third step shifts the integration variable by $x_c$ in the first integral, and the last step evaluates the integral of the dropped terms. These are the terms of Eq.~\eqref{eq:Im_utux} beyond first order in $\zeta_L$, dropped in Eq.~\eqref{eq:Im_utux_lin}. Each of them contains at least two factors of $\zeta_L$, multiplied by the coefficients $u_R-u_0$, $|u_R|^2-|u_0|^2$ or $u_R^2-u_0^2$. These are themselves tails of the right soliton away from its core: with $u_R-u_0=\zeta_R=\zeta(x-x_c)$,
\begin{equation}
u_R-u_0=\zeta_R,\qquad |u_R|^2-|u_0|^2=2\Re\big(u_0^\ast\zeta_R\big)+|\zeta_R|^2,\qquad u_R^2-u_0^2=2u_0\,\zeta_R+\zeta_R^2,
\label{eq:coef_tails}
\end{equation}
so each coefficient vanishes with $\zeta_R$ and is, to leading order, linear in it. Away from the core of the right soliton, $\zeta_R(x)$ is its tail at distance $|x-x_c|$; at the midpoint it equals $\zeta(-x_c)=\zeta(x_c)$, of order $|\zeta(x_c)|$. Near the midpoint every dropped term is therefore a product of at least three tails, of order $|\zeta(x_c)|^3$, while at the core of the right soliton the coefficients are of order one but $\zeta_L^2$ is of order $|\zeta(x_c)|^4$. After integration, the dropped terms thus contribute $O(|\zeta(x_c)|^3)$, while the retained term is of order $|\zeta(x_c)|^2$.

In Eq.~\eqref{eq:intterm_G}, $x_c$ enters through the argument of $\zeta$ and through the lower limit of the integral. To make this dependence explicit, we use the tail of the single soliton. On $[-x_c,\infty)$ the argument of $\zeta$ satisfies $x+2x_c\ge x_c$, so $\zeta(x+2x_c)$ can be replaced by the linear tail $\eta(x+2x_c)$, the decaying solution of the linearized Eq.~\eqref{eq:lin_eta} given by Eqs.~\eqref{eq:tail_1}--\eqref{eq:tail_2}:
\begin{equation}
2\int_0^{\infty}\Im\big(u^\ast_t\,u_x\big)\,dx=-2\int_{-x_c}^{\infty}\Re\big(G(x)\,\eta(x+2x_c)\big)\,dx+O(|\eta(x_c)|^3).
\label{eq:intterm_eta}
\end{equation}
In exponential form, the tail of Eqs.~\eqref{eq:tail_1}--\eqref{eq:tail_2}, with real $C_j$ and $\theta_j$, reads
\begin{equation}
\begin{aligned}
\eta(z)&=\sum_{j=1,2}\Big[A_j\,e^{\lambda_jz}+B_j^\ast\,e^{\lambda_j^\ast z}\Big],\qquad
\lambda_1=-r+ik,\quad \lambda_2=-k-ir,\\
A_j&=i\,u_0^2\,\mathcal{C}_j,\qquad B_j=\Big(1+\sqrt{1-|u_0|^4}\Big)\,\mathcal{C}_j,\qquad
\mathcal{C}_1=C_1e^{i\theta_1},\quad \mathcal{C}_2=C_2e^{-i\theta_2}.
\end{aligned}
\label{eq:eta_exp}
\end{equation}
Substituting into Eq.~\eqref{eq:intterm_eta},
\begin{equation}
2\int_0^{\infty}\Im\big(u^\ast_t\,u_x\big)\,dx=-2\int_{-x_c}^{\infty}\Re\bigg(G(x)\sum_{j=1,2}\Big[A_j\,e^{\lambda_j(x+2x_c)}+B_j^\ast\,e^{\lambda_j^\ast(x+2x_c)}\Big]\bigg)\,dx+O(|\eta(x_c)|^3).
\label{eq:intterm_exp}
\end{equation}
Using $e^{\lambda(x+2x_c)}=e^{2\lambda x_c}e^{\lambda x}$ and $\int\Re(\cdot)=\Re\int(\cdot)$,
\begin{equation}
\begin{aligned}
2\int_0^{\infty}\Im\big(u^\ast_t\,u_x\big)\,dx
&=-2\int_{-x_c}^{\infty}\Re\bigg(\sum_{j=1,2}\Big[A_j\,e^{2\lambda_jx_c}\,G(x)\,e^{\lambda_jx}+B_j^\ast\,e^{2\lambda_j^\ast x_c}\,G(x)\,e^{\lambda_j^\ast x}\Big]\bigg)\,dx+O(|\eta(x_c)|^3)\\
&=-2\sum_{j=1,2}\Re\bigg[A_j\,e^{2\lambda_jx_c}\int_{-x_c}^{\infty}G(x)\,e^{\lambda_jx}\,dx
+B_j^\ast\,e^{2\lambda_j^\ast x_c}\int_{-x_c}^{\infty}G(x)\,e^{\lambda_j^\ast x}\,dx\bigg]+O(|\eta(x_c)|^3).
\end{aligned}
\label{eq:intterm_fact}
\end{equation}
Extending the integrals to $-\infty$,
\begin{equation}
2\int_0^{\infty}\Im\big(u^\ast_t\,u_x\big)\,dx
=-2\sum_{j=1,2}\Re\bigg[A_j\,e^{2\lambda_jx_c}\int_{-\infty}^{\infty}G(x)\,e^{\lambda_jx}\,dx
+B_j^\ast\,e^{2\lambda_j^\ast x_c}\int_{-\infty}^{\infty}G(x)\,e^{\lambda_j^\ast x}\,dx\bigg]+O(|\eta(x_c)|^3).
\label{eq:intterm_ext}
\end{equation}
The extension adds to the right-hand side the terms
\[
-2\sum_{j=1,2}\Re\bigg[A_j\,e^{2\lambda_jx_c}\int_{-\infty}^{-x_c}G(x)\,e^{\lambda_jx}\,dx
+B_j^\ast\,e^{2\lambda_j^\ast x_c}\int_{-\infty}^{-x_c}G(x)\,e^{\lambda_j^\ast x}\,dx\bigg].
\]
Their largest contribution comes from the slow mode, $j=2$: there $|e^{2\lambda_2x_c}|=e^{-2kx_c}$, and since $G$ decays like $e^{-2k|x|}$ as $x\to-\infty$, both $|u_s|^2-|u_0|^2$ and $u_{s,x}$ decaying like $e^{-k|x|}$, while $e^{\lambda_2x}$ grows like $e^{k|x|}$, the integral over $(-\infty,-x_c]$ is of order $e^{-kx_c}$. The added terms are therefore of order $e^{-3kx_c}$, i.e.\ $O(|\eta(x_c)|^3)$, the order already neglected.
We define the two-sided Laplace transform of $G$,
\begin{equation}
\widehat{G}(\lambda)=\int_{-\infty}^{\infty}G(x)\,e^{\lambda x}\,dx ,
\label{eq:Ghat}
\end{equation}
i.e.,\ the Laplace transform $\int G(x)\,e^{-sx}\,dx$ evaluated at $s=-\lambda$. By the same decay of $G$, and since $e^{\lambda_1x}$ grows like $e^{r|x|}$, the integrals converge if $r<2k$, which holds for $\Delta\gtrsim2$ and thus for the parameters used in this work. Equation~\eqref{eq:intterm_ext} becomes
\begin{equation}
2\int_0^{\infty}\Im\big(u^\ast_t\,u_x\big)\,dx
=-2\sum_{j=1,2}\Re\Big[A_j\,\widehat{G}(\lambda_j)\,e^{2\lambda_jx_c}+B_j^\ast\,\widehat{G}(\lambda_j^\ast)\,e^{2\lambda_j^\ast x_c}\Big]+O(|\eta(x_c)|^3).
\label{eq:intterm_laplace}
\end{equation}
Using $\Re(z^\ast)=\Re z$ on the second term of each mode, $\Re\big[B_j^\ast\,\widehat{G}(\lambda_j^\ast)\,e^{2\lambda_j^\ast x_c}\big]=\Re\big[B_j\,\widehat{G}(\lambda_j^\ast)^\ast\,e^{2\lambda_jx_c}\big]$, so that
\begin{equation}
2\int_0^{\infty}\Im\big(u^\ast_t\,u_x\big)\,dx=-2\sum_{j=1,2}\Re\Big[Z_j\,e^{2\lambda_jx_c}\Big]+O(|\eta(x_c)|^3),\qquad
Z_j=A_j\,\widehat{G}(\lambda_j)+B_j\,\widehat{G}(\lambda_j^\ast)^\ast .
\label{eq:intterm_Z}
\end{equation}
With $Z_j=|Z_j|\,e^{i\arg Z_j}$ and $\lambda_1=-r+ik$, $\lambda_2=-k-ir$, each mode gives a damped cosine:
\begin{equation}
2\int_0^{\infty}\Im\big(u^\ast_t\,u_x\big)\,dx=-2|Z_1|\,e^{-2rx_c}\cos\big(2kx_c+\arg Z_1\big)-2|Z_2|\,e^{-2kx_c}\cos\big(2rx_c-\arg Z_2\big)+O(|\eta(x_c)|^3).
\label{eq:intterm_cos}
\end{equation}
\subsubsection{The force and its leading order}\label{sec:together}

The force on the right soliton is the rate of change of the momentum of the right half-line at $t=0$, $F=dP_{[0,\infty)}/dt\,\big|_{t=0}$. By Eq.~\eqref{eq:dPdt} it is the sum of the boundary term~\eqref{eq:bterm_result} and the integral term~\eqref{eq:intterm_cos}:
\begin{equation}
\begin{aligned}
F={}&-2|u_0|^2|\zeta(x_c)|^2-4\big(\Re(u_0^\ast\zeta(x_c))\big)^2\\
&-2|Z_1|\,e^{-2rx_c}\cos\big(2kx_c+\arg Z_1\big)-2|Z_2|\,e^{-2kx_c}\cos\big(2rx_c-\arg Z_2\big)+O(|\eta(x_c)|^3).
\end{aligned}
\label{eq:F}
\end{equation}
Replacing $\zeta(x_c)$ by the tail $\eta(x_c)$ of Eq.~\eqref{eq:eta_exp}, and noting that $|\zeta(x_c)|$ is of order $e^{-kx_c}$, the force in terms of $x_c$ alone reads
\begin{equation}
\begin{aligned}
F={}&-2|u_0|^2|\eta(x_c)|^2-4\big(\Re(u_0^\ast\eta(x_c))\big)^2\\
&-2|Z_1|\,e^{-2rx_c}\cos\big(2kx_c+\arg Z_1\big)-2|Z_2|\,e^{-2kx_c}\cos\big(2rx_c-\arg Z_2\big)+O\big(e^{-3kx_c}\big),\\
\eta(x_c)={}&\sum_{j=1,2}\Big[A_j\,e^{\lambda_jx_c}+B_j^\ast\,e^{\lambda_j^\ast x_c}\Big].
\end{aligned}
\label{eq:F_xc}
\end{equation}

Recall that, as discussed above, the tail consists of two modes decaying at different rates. Keeping only the slowest mode, $j=2$, with $e^{\lambda_2x_c}=e^{-kx_c}e^{-irx_c}$, the tail at the midpoint is $\eta(x_c)\simeq e^{-kx_c}\big(A_2e^{-irx_c}+B_2^\ast e^{irx_c}\big)$. Writing the boundary terms as $-4|u_0|^2|\eta|^2-2\Re\big(u_0^{\ast2}\eta^2\big)$,
\begin{equation}
-4|u_0|^2|\eta(x_c)|^2-2\Re\big(u_0^{\ast2}\eta(x_c)^2\big)
=e^{-2kx_c}\Big\{-4|u_0|^2\big(|A_2|^2+|B_2|^2\big)-2\Re\Big[\big(u_0^{\ast2}A_2^2+u_0^2B_2^2+4|u_0|^2A_2B_2\big)e^{-2irx_c}\Big]\Big\},
\label{eq:bterm_slow}
\end{equation}
where the constant $-4\Re\big(u_0^{\ast2}A_2B_2^\ast\big)$ vanishes, since by Eq.~\eqref{eq:eta_exp} $u_0^{\ast2}A_2B_2^\ast=i|u_0|^4\big(1+\sqrt{1-|u_0|^4}\big)|\mathcal{C}_2|^2$ is imaginary. Adding the $j=2$ integral term, $-2e^{-2kx_c}\Re\big[Z_2e^{-2irx_c}\big]$, and using $-2\Re\big(\mathcal{Z}e^{-i\vartheta}\big)=2|\mathcal{Z}|\cos(\vartheta-\arg\mathcal{Z}+\pi)$,
\begin{equation}
F\simeq e^{-2kx_c}\Big[\mathcal{A}_0+\mathcal{A}_2\cos\big(2rx_c+\varphi\big)\Big],
\label{eq:F_slow}
\end{equation}
with
\begin{equation}
\begin{aligned}
\mathcal{A}_0&=-4|u_0|^2\big(|A_2|^2+|B_2|^2\big)=-4|u_0|^2\,C_2^2\Big(|u_0|^4+\big(1+\sqrt{1-|u_0|^4}\big)^2\Big),\\
\mathcal{A}_2&=2|\mathcal{Z}|,\qquad \varphi=\pi-\arg\mathcal{Z},\qquad
\mathcal{Z}=Z_2+u_0^{\ast2}A_2^2+u_0^2B_2^2+4|u_0|^2A_2B_2 .
\end{aligned}
\label{eq:A0A2}
\end{equation}
The neglected terms involve the fast mode and decay at least as $e^{-(r+k)x_c}$, so Eq.~\eqref{eq:F_slow} is accurate when $e^{-(r-k)x_c}\ll1$. It is also important to appreciate that per Eq.~(\ref{eq:A0A2}), and accounting for the decay coefficients of the solitary wave tail, all coefficients in Eq.~(\ref{eq:F_slow}) can be explicitly calculated, as indeed we do in Section~\ref{sec:existence} for the parametric case examples of interest. Accordingly, the force expression of Eq.~(\ref{eq:F_slow}) captures the oscillatorily decaying exponential dependence of the inter-soliton force for the quartic LLE model as a function of the solitonic separation. 
We provide a more detailed expression of the full two-mode result in the 
Appendix, including for the particular values used for the numerical computations
herein.
We now turn to the numerical examination of both our single- and multi-solitary wave analysis results.

\section{Numerical Results}\label{numResult}

\subsection{Numerical Methods}\label{sec:numMethods}
{In order to find steady state configurations (either single or multi-soliton) we first discretize Eq. (\ref{eq:llestatic}) in $x$ over the region $-L \le x \le L$ using $N$ points, turning the differential equation into a system of algebraic equations, using the Fast Fourier Transform for the derivatives (as in~\cite{trefethen_2000}). This imposes periodic boundary conditions on Eq. (\ref{eq:llestatic}). We then employ the Matlab `fsolve' command to find a solution to the discrete system. This command combines a version of Newton's method with the Steepest Descent method (switching from one to the other when needed), and requires an initial guess or initializer. 

For the initializer we choose a Gaussian of the form $f(x)=a e^{-(x-p)^2/s^2}$, or a sum of such Gaussians, added to a single background constant $u_0$, where the $a$'s and $u_0$ are complex constants and the $p$'s and $s$'s are real constants. For nearly all cases, $s=1$ (the only exception is in Fig.~\ref{fig:bfig9}). For example an initializer such as 
\begin{equation}
a_1e^{-(x-p_1)^2} +a_2e^{-(x-p_2)^2}+u_0,
\label{eq:Gaussian}
\end{equation}
where $p_1=\frac{1}{2} \Delta x$ and $p_2=-\frac{1}{2} \Delta x$ could be used for a configuration of two solitons separated by $\Delta x$, with background $u_0$ (which is determined by the choice of $\Delta$ and $S$ in Eq. (\ref{eq:llestatic})). The choice of $\Delta x$ (and hence $p_1$ and $p_2$) is critical, as we will show that only certain discrete soliton separation values give rise to steady states (note that $\Delta x$ is unrelated to the grid resolution). On the other hand, many different values of $a_1$ and $a_2$ converge to the same steady state.

When we dynamically evolve a given initial condition, we discretize
  Eq.~(1) in $x$ in the same way as Eq.~(2), which yields a system of $N$
  (complex) ordinary differential equations in time (the method of lines),
  again with periodic boundary conditions. This system is integrated with
  Matlab's adaptive Runge--Kutta solver `ode23', with relative and absolute
  tolerances \texttt{RelTol}$=10^{-12}$ and \texttt{AbsTol}$=10^{-12}$. Since the
  quartic term makes the system stiff (the largest eigenvalues of the
  discretized operator are of order $k_{\max}^4\approx3\times10^5$, with
  $k_{\max}=\pi N/2L$), the adaptive step-size control keeps the step
  small enough for stability. We verified the accuracy of the time
  integration by repeating representative runs with tolerances reduced by
  a factor of 10, which produced indistinguishable results. Two types of initial conditions are evolved in this paper: steady states, which result from using the output of `fsolve' as described above, and Gaussian approximations to such steady states, created using Eq. (\ref{eq:Gaussian}). In this case it is important to choose the $a$ values so that the initializer for `fsolve' matches the steady-state  output in height. We can then either evolve Eq. (\ref{eq:lle}) using the steady-state two-soliton system, or evolve the initializer approximation to the steady state.

Finally we comment on the values of $L$ and $N$ chosen here. To ensure convergence, once a value of $L$ is chosen, $N$ can be chosen by systematically increasing its value until the solution stabilizes (fix $L$ and increase $N$). For $L=40$ we have found that $N=600$ is sufficient. Larger $L$ values are sometimes required; we have found that $(L,N)$ values $(80,1200)$ and $(160,2400)$ work similarly well. Because of the assumption of periodic boundary conditions, we must be careful to choose $L$ sufficiently large also, so we must compare the solution for $(40,600)$ with the solution for $(80,1200)$ (and so on) and look for stabilization with increasing $L$. The values $L=80$ and $N=1200$ were used for the figures in this paper. We also note that a similar process was used to determine the accuracy of the eigenvalue plots (fixing $L$ and increasing $N$ to convergence then increasing $L$), where we use Matlab's `eig' command for the relevant eigenvalue computations.}

\subsection{Existence and Stability Computations}\label{sec:existence}

\begin{figure}[h]
\begin{center}
\begin{subfigure}[t]{0.32\textwidth}
\centering\includegraphics[width=\linewidth]{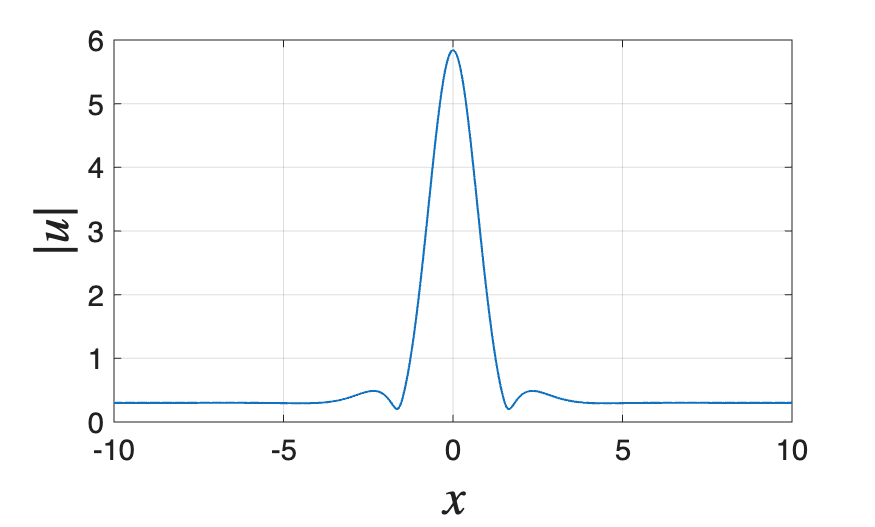}
\caption{}
\end{subfigure}
\begin{subfigure}[t]{0.32\textwidth}
\centering\includegraphics[width=\linewidth]{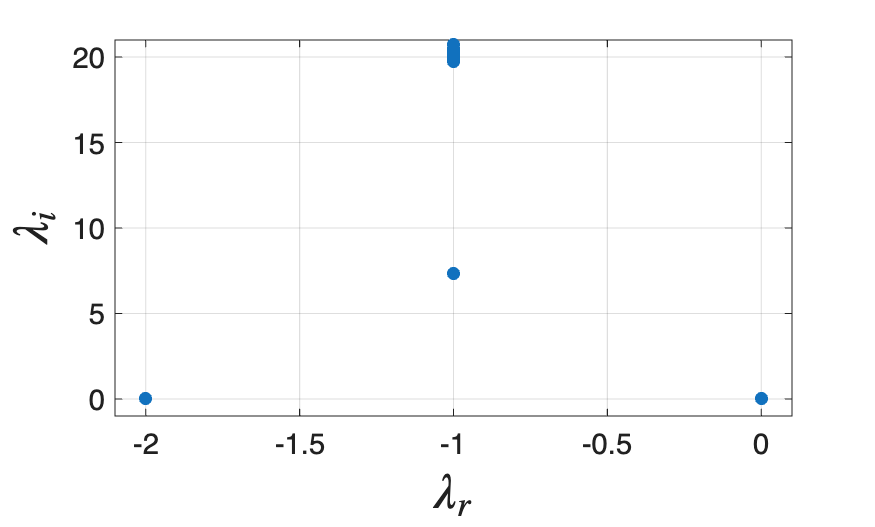}
\caption{}
\end{subfigure}
\end{center}
\caption{Absolute value of the field for a single soliton (a), and spectral plot $(\lambda_r,\lambda_i)$ of the eigenvalue $\lambda=\lambda_r + i \lambda_i$ (b), indicating that the soliton is stable.} 
\label{bfig1}
\end{figure}

We now turn to a numerical exploration of the model in order to examine the validity of our theoretical predictions. In what follows, we take $\Delta=20$ and $S=6$, unless it is explicitly pointed out otherwise.  In Fig.~\ref{bfig1} we set up our {fundamental} CS, namely the single-hump solitary wave (Fig.~\ref{bfig1}(a)) and showcase its spectral stability in Fig.~\ref{bfig1}(b). As a direct calculation based on the linearized equations demonstrates, the spectrum of the LLE problem in Fig.~\ref{bfig1}(b) reflects that of the Hamiltonian problem, shifted due to the dissipative term proportional to $-u$ in Eq.~(\ref{eq:lle}). Accordingly, the spectrum is not symmetric around $\lambda_r=0$, but rather around $\lambda_r=-1$ as is evident in the figure. Moreover, since the model remains translationally invariant, {an eigenvalue lies at $\lambda=0$, with the derivative $u_x$ of the soliton profile as its eigenfunction, as a direct consequence of this translational symmetry.}
In turn, this implies, given the symmetry around $-1$ that a second eigenvalue can be fully determined and found to be at $\lambda_r=-2$. The rest of the spectrum involves a ``breathing'' mode (however a rapidly damped one since it bears a real part of $\lambda_r=-1$) and the continuous spectrum which is also rapidly decaying in time due to having $\lambda_r=-1$. This is the entirety of the spectrum for a cavity soliton shown in Fig.~\ref{bfig1}(a) on top of a non-vanishing background satisfying Eq.~(\ref{eq:llestatic}). As discussed previously, the tails of the cavity soliton are in line with the analytical prediction for the stable spiral of a fixed point reflecting the solution of Eq.~(\ref{eq:llestatic}).

\begin{figure}[h]
\begin{center}
\begin{subfigure}[t]{0.32\textwidth}
\centering\includegraphics[width=\linewidth]{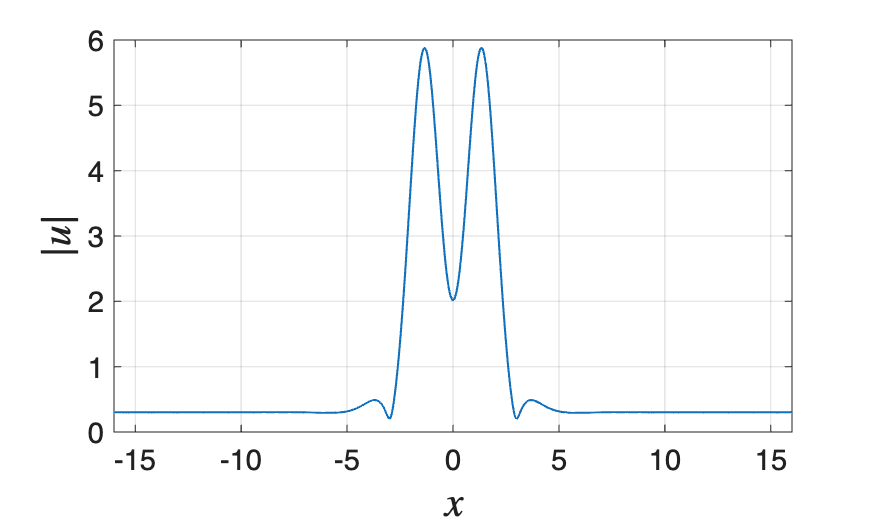}
\caption{$dx_1=2.6845$}
\end{subfigure}
\begin{subfigure}[t]{0.32\textwidth}
\centering\includegraphics[width=\linewidth]{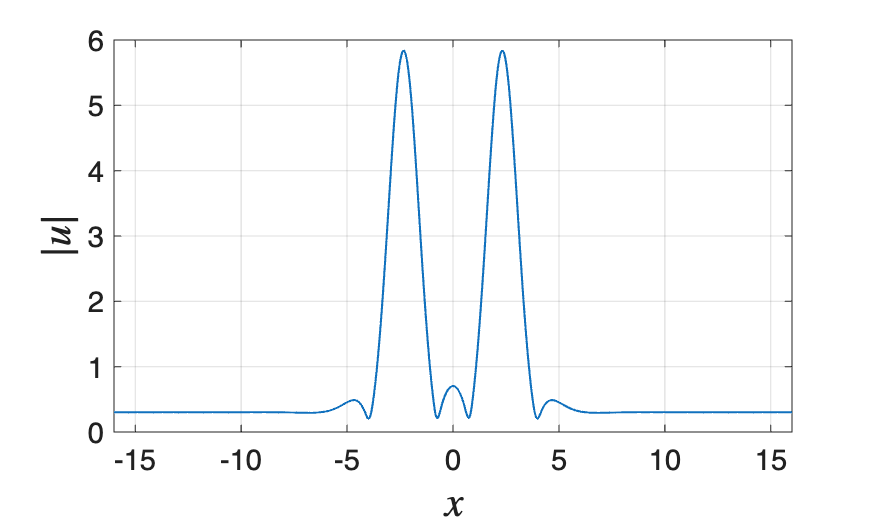}
\caption{$dx_2=4.6590$}
\end{subfigure}
\begin{subfigure}[t]{0.32\textwidth}
\centering\includegraphics[width=\linewidth]{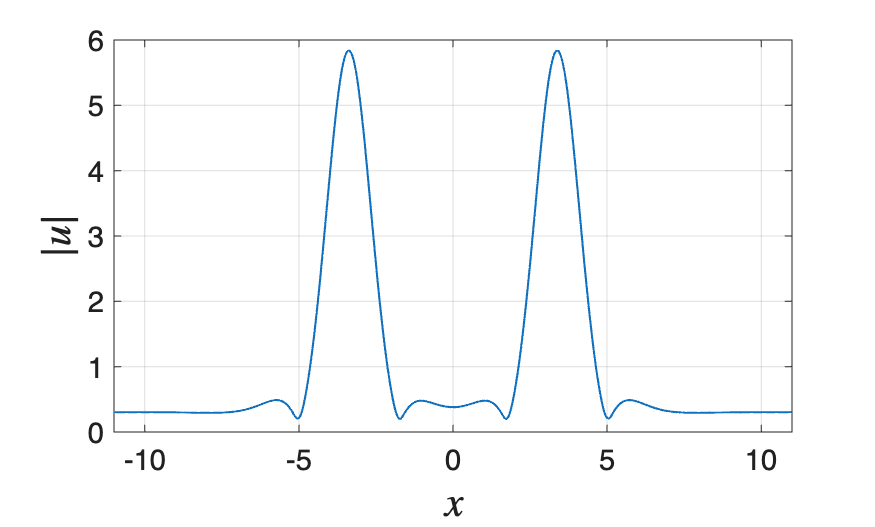}
\caption{$dx_3=6.7640$}
\end{subfigure}
\end{center}
\begin{center}
\begin{subfigure}[t]{0.32\textwidth}
\centering\includegraphics[width=\linewidth]{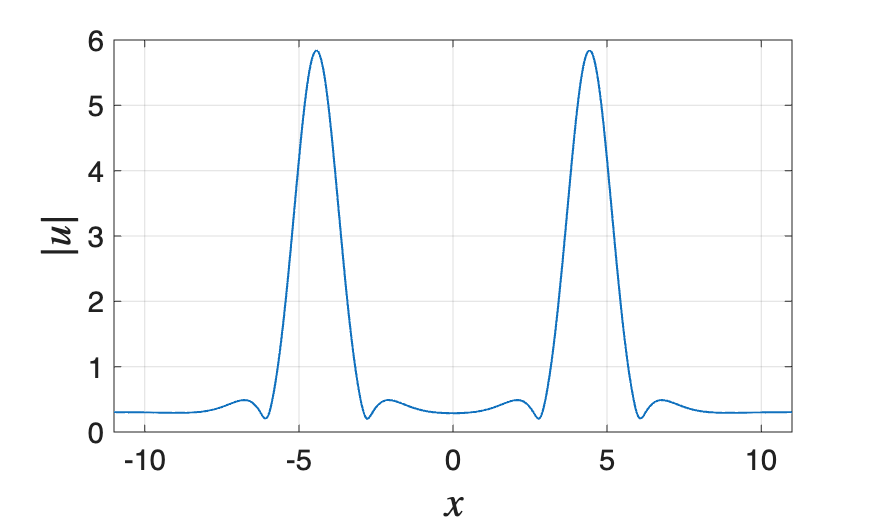}
\caption{$dx_4=8.8593$}
\end{subfigure}
\begin{subfigure}[t]{0.32\textwidth}
\centering\includegraphics[width=\linewidth]{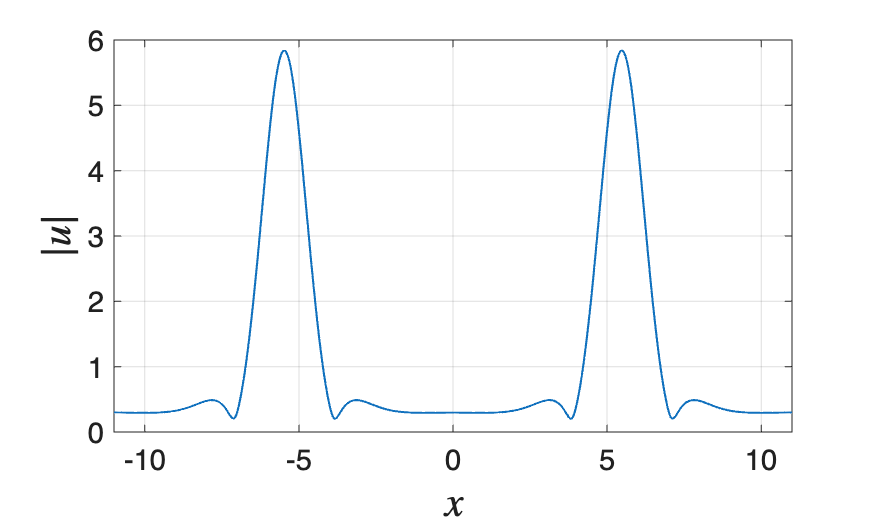}
\caption{$dx_5=10.9532$}
\end{subfigure}
\end{center}
\captionsetup{justification=raggedright}
\caption{The first 5 possible $dx_i$ ($i=1:5$) spacings for soliton molecules comprising two solitons in the case of
$\Delta=20$ and $S=6$. {The graphs are the output of `fsolve' 
for the peak positions, following the numerical methodology explained in subsection \ref{sec:numMethods}}.}
\label{fig:bfig2}
\end{figure}

\begin{figure}[h]
\begin{center}
\begin{subfigure}[t]{0.32\textwidth}
\centering\includegraphics[width=\linewidth]{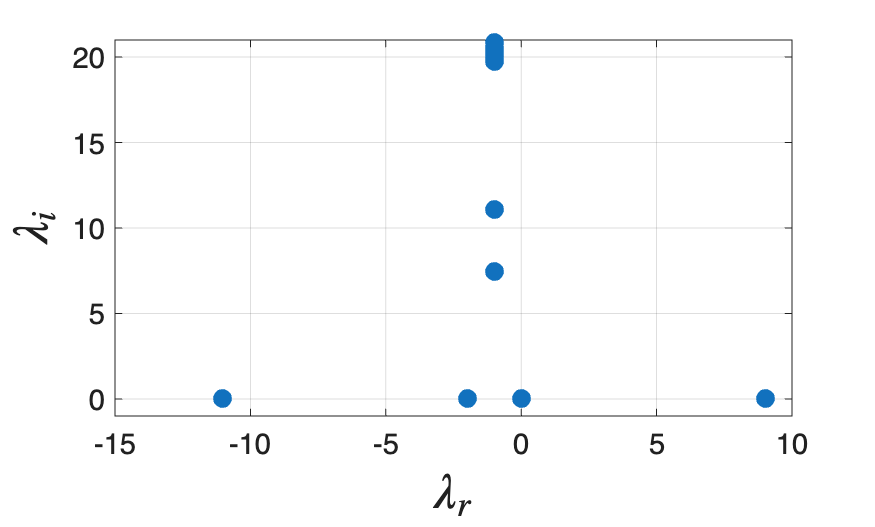}
\caption{$dx_1$ spacing, unstable}
\end{subfigure}
\begin{subfigure}[t]{0.32\textwidth}
\centering\includegraphics[width=\linewidth]{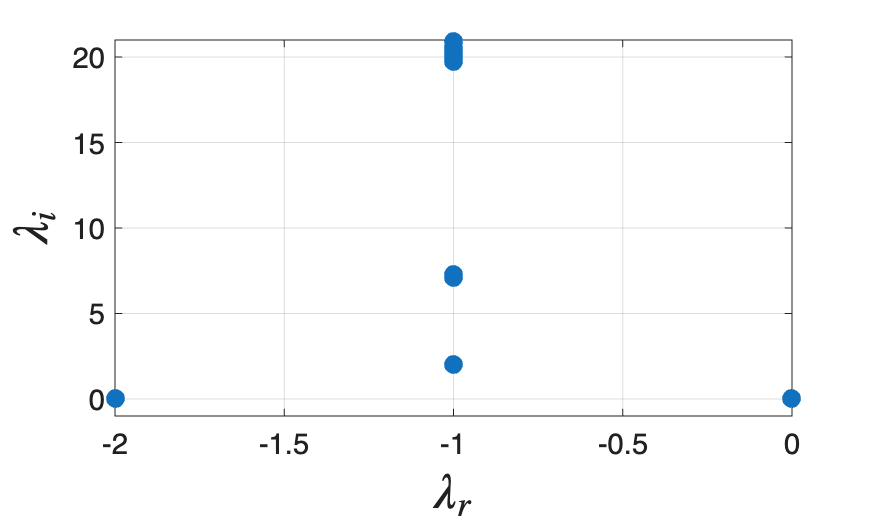}
\caption{$dx_2$ spacing, stable}
\end{subfigure}
\begin{subfigure}[t]{0.32\textwidth}
\centering\includegraphics[width=\linewidth]{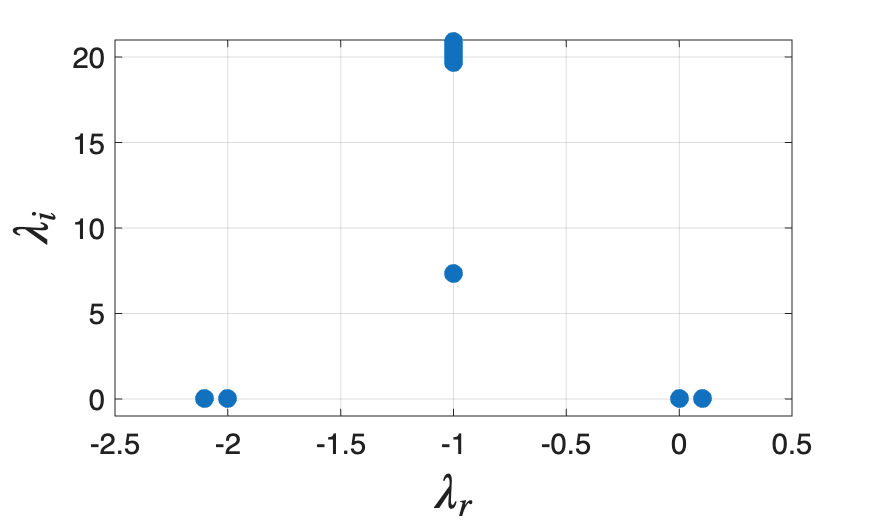}
\caption{$dx_3$ spacing, unstable}
\end{subfigure}
\end{center}
\begin{center}
\begin{subfigure}[t]{0.32\textwidth}
\centering\includegraphics[width=\linewidth]{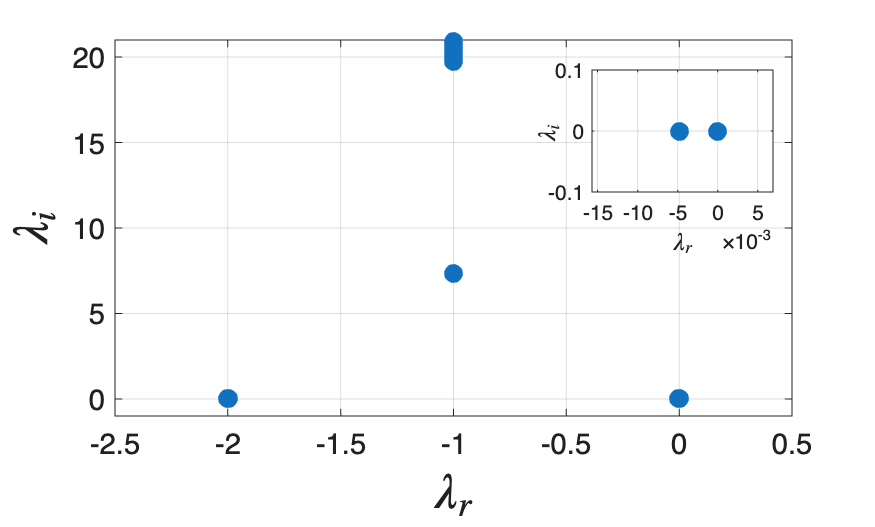}
\caption{$dx_4$ spacing, stable}
\end{subfigure}
\begin{subfigure}[t]{0.32\textwidth}
\centering\includegraphics[width=\linewidth]{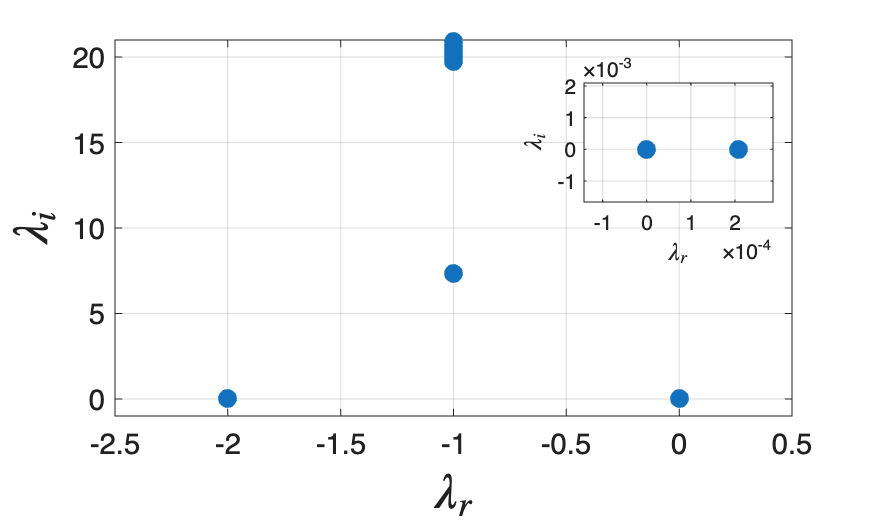}
\caption{$dx_5$ spacing, unstable}
\end{subfigure}
\end{center}
\captionsetup{justification=raggedright}
\caption{Spectral plane plots for the first $5$ possible $dx_i$ ($i=1:5$) spacings for two-soliton molecules, with stability alternating between stable and unstable states, are shown in Fig.~\ref{fig:bfig2}(a)--(e), respectively.} 
\label{bfig3}
\end{figure}

Having constructed such a fundamental wave structure, it is natural to turn to the workhorse of the present study, i.e., the two-soliton bound states, or as we will otherwise refer to them the {\sl soliton molecules}. Such molecules are represented in Fig.~\ref{fig:bfig2}, in line with the predictions of the effective force calculation in Section~\ref{sec:Manton} following the adapted analog
(for our damped-driven system) of Manton's approach~\cite{Manton:1979kf}. Here, we show the first $5$ such equilibria in the figure, which per the topological expectation of our one-dimensional system alternate in their respective stability properties which are, in turn, shown in Fig.~\ref{bfig3}. These equilibria can be found to be at peak-to-peak distances of $2.6845$, $4.6590$, $6.7640$, $8.8593$, $10.9532$ for converged (using `fsolve') two soliton configurations based on initializers as in Eq. (\ref{eq:Gaussian}). For a given steady state, we can calculate these distances to greater accuracy than the grid resolution using regression and optimization (via Matlab's `refinepeaks' command used on the result of the `findpeaks' command). These $dx_i$ values can then be compared with the first five vanishings of the force calculated in Section~II B.  

It can be seen in Fig.~\ref{bfig3} that, in line with what was found also in the Hamiltonian analog of the problem~\cite{Tsolias_2021}, the soliton pairs now bear two sets of modes associated with translation. The first one still arises at $\lambda_r=0$ (global translation) and $\lambda_r=-2$, its symmetric with respect to the line of $\lambda_r=-1$. These modes are associated with the ``in-phase'' motion of the two solitary waves,  where they both move in the same direction. There is, however, crucially a {\it second} pair reflecting the relative (or out-of-phase) motion of the two solitary waves. It is the latter that is primarily responsible for the instability (for the first, third and fifth branch within Fig.~\ref{bfig3}) and the stability (for the second and fourth branch in Fig.~\ref{bfig3}) of the corresponding soliton molecules. As the figure shows, these modes become exponentially weaker as the inter-soliton distance increases and a higher molecule branch is accessed. In essence, they reflect a potential energy landscape that involves saddles and nodes in succession, within the relevant effective one-degree-of-freedom picture associated with the relative motion of the two solitary waves. 

As an aside, we mention that the rest of the spectrum of the soliton molecules is straightforward to interpret as well. The continuous spectrum is the same as that of a single cavity soliton. This reflects, per the consideration of Weyl's theorem, and of the solitons constituting a compact perturbation to the background homogeneous solution, the dissipative nature of the continuous spectrum associated with the homogeneous solution. On the other hand, instead of a single localized mode on the axis with $\lambda_r=-1$, we now have two such modes reflecting the in-phase and out-of-phase breathing of the amplitudes/widths of the cavity solitons; in Fig. \ref{bfig3}(b)-(e) the two corresponding eigenvalues with positive imaginary part, on the line $\lambda_r=-1$, are nearly indistinguishable.

It is exactly the potential energy landscape mentioned above, and the dissipative dynamics within it~\cite{Silvestri:25} that we now turn to, aided by the
analysis of Section~\ref{sec:Manton}.
More precisely, what we show in Fig.~\ref{fig:bfig4} concerns the measurement of the acceleration of the solitary waves for different values of their initial separation $\Delta x$ in blue, and both a one mode and two mode estimate of the force between them, divided by an estimate of the mass (explained in the next paragraph). For the acceleration data we consider an Ansatz consisting of two individual solitons at different distances $\Delta x$ and we measure their initial acceleration numerically using a short dynamic simulation. {Specifically, the acceleration is that of the right soliton,
  $\ddot{x}_c$, where $x_c(t)$ is the location of its peak, extracted from a
  quadratic fit of $x_c(t)$ over $0<t<0.15$.}
The precise location of the zero crossings becomes evident in the semi-logarithmic graph in Fig.~\ref{fig:bfig4}(a). The latter, through its deep dips, reflects the points where the force vanishes. 
A further zoom-in showcasing the region where the asymptotic approximations
should progressively improve as concerns capturing the zero crossings
is shown in Fig.~\ref{fig:bfig4}(b).
Moreover, the nature of the acceleration before and after the zero crossing reflects the stability of the equilibrium, e.g., going from negative to positive acceleration means that cavity solitons at lower distances than the equilibrium move toward even lower ones, while ones with higher distances than the equilibrium move to higher ones, thus rendering the first equilibrium an unstable one. This is in line with our earlier observations. 

{We now discuss the  comparison of this acceleration data to the force between the solitons, with the one-mode  and the two-mode approximations. 
To examine an optimal one-mode approximation,
the tail of the single soliton was fitted with a single, freely chosen pair of exponentials, where the fitted exponent is $-1.48317+1.50099\,i$. It is important
to note that this is between those of the two modes of Eqs.~\eqref{eq:tail_1}--\eqref{eq:tail_2}. Inserting this effective mode in place of the slow mode in Eqs.~\eqref{eq:F_slow}--\eqref{eq:A0A2} gives a one-mode approximation to the force
\begin{equation}
\label{eq:oneModeForce}
F\simeq e^{-1.48317\,\Delta x}\big[\mathcal{A}_0+\mathcal{A}_2\cos(1.50099\,\Delta x+0.8361)\big]
\end{equation}
with $\mathcal{A}_0=-21.07$ and $\mathcal{A}_2=7758.5$. Recall that $\Delta x=2x_c$. In 
both panels of Fig.~\ref{fig:bfig4}
we show the calculated force, divided by a quantity representing the mass, in dashed red. The value used for the mass is $m=6.58$, which was chosen in order to align  the two curves in the region $6 \le \Delta x \le 18$, using an average of the peak values. The value of $m$ is obtained here by fitting; below we show that it is consistent with the independently computed linearization spectra of the two-soliton states. Nevertheless, for our present purposes, we remark that
since it is just a multiplicative factor, it does not affect the zeros. {We also show the two-mode force of Eq.~\eqref{eq:F_xc} in dotted black, divided
by the {\it same} mass, thus illustrating the consistency of the relevant
notion. In the zoom of panel (b) one can see that the two-mode approximation follows the acceleration throughout, whereas the one-mode approximation slightly deviates from the acceleration on the left side of the panel. Note that we can see this same effect in Table \ref{tab:force_zeros} for $n=2$ to $n=5$. The numerical details of the two-mode calculation are further elaborated upon for completeness in Appendix B.
Here we focus on the comparison of the explicit predictions for the 
bound-state two-soliton equilibria.} 

\begin{figure}[h]
\begin{center}
\begin{subfigure}[t]{0.45\textwidth}
\centering\includegraphics[width=\linewidth,height=0.8\linewidth]
{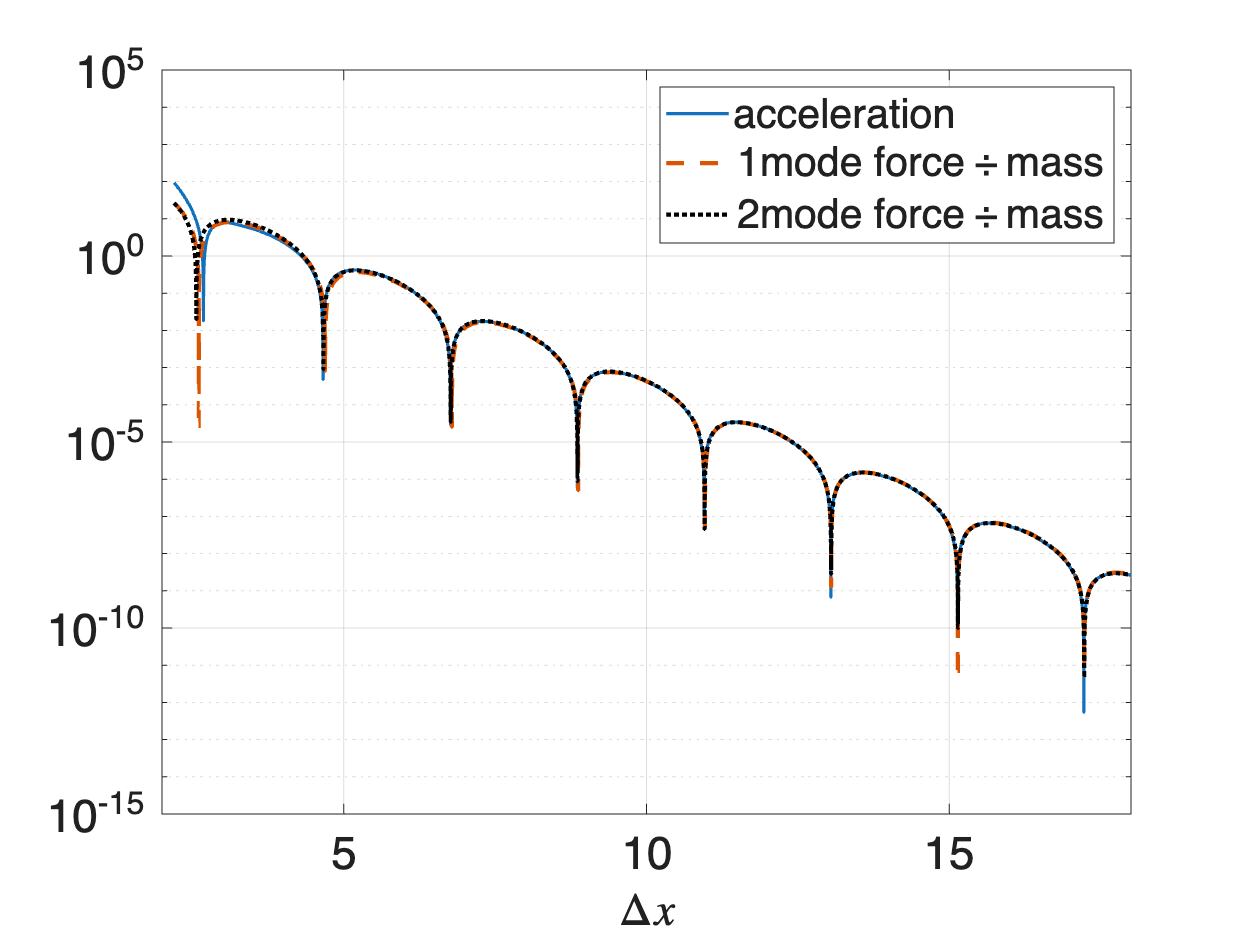}
\caption{Logarithmic y-scale}
\end{subfigure}
\begin{subfigure}[t]{0.45\textwidth}
\centering\includegraphics[width=\linewidth,height=0.8\linewidth]
{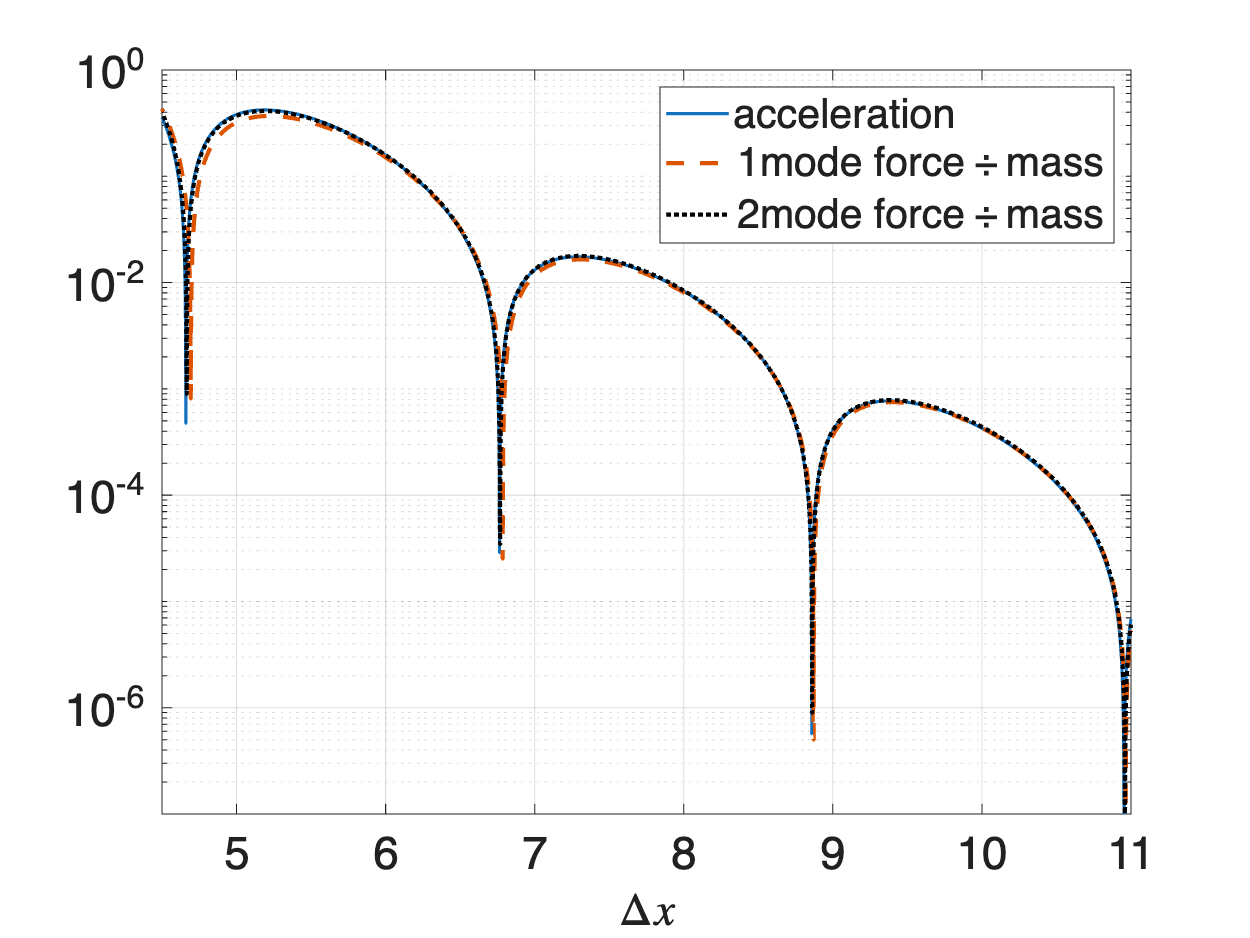}
\caption{Zoom with logarithmic y-scale}
\end{subfigure}
\end{center}
\captionsetup{justification=raggedright}
\caption{{Absolute values of the initial acceleration and of the calculated force divided by the mass, versus the separation $\Delta x$; the sharp dips mark sign changes.}
The blue solid line represents data obtained by starting two solitons with the given separation distance and then calculating the acceleration at the beginning of a simulation run, up to $t=0.15$ for most cases, smaller when necessary for the smallest separation values. The dashed red line represents a one-mode approximation of the force divided by the mass $m=6.58$, as given in Eq.~\eqref{eq:oneModeForce}. The dotted black line represents a two-mode approximation of the force divided by the mass. Panel (a) indicates the overall good fit of both the one and two mode approximations in a semilog plot. Panel (b), a zoom into panel (a), shows that in fact the two mode approximation provides a better fit to the acceleration than that of the one-mode at the left end of the panel and then transitions to practically agreeing with the one-mode approximation and the acceleration on the right. {The accelerations were sampled in steps of $0.2$ in $\Delta x$ and then cubic spline interpolation were used to create the graphs}.}
\label{fig:bfig4}
\end{figure}

{Table~\ref{tab:force_zeros} lists the separations at which the force changes sign, computed using the one-mode approximation of Eq. (\ref{eq:oneModeForce}) shown in column~3, the two-mode calculation of Eq. (\ref{eq:F_xc}) (column 4), as well as the zeros of the acceleration data (column 2, using cubic spline interpolation) and the values of the first five $dx_i$ (column 5). At $n=1$ both force approximations miss the zero of the acceleration by about $0.1$: at this separation the solitons overlap at their cores and the superposition~\eqref{eq:twosol} is no longer a good approximation of the two-soliton state. For higher $n$'s we can clearly see the progressively better agreement
with the asymptotic formulae.
The two-mode approximation is substantially more accurate for \(n=2\) through \(n=5\), reducing the mean relative error against the acceleration data from approximately 0.310\% to 0.062\%, an improvement by a factor of about five. 
Nevertheless, both approximations do an {\it excellent} job in capturing
the relevant equilibria quantitatively.
For \(n\geq6\), both approximations have errors below 0.06\% with respect to the
acceleration data.
}

\begin{table}[h]
\centering
\begin{tabular}{|c|c|c|c|c|}
\hline
$n$ & zero of acceleration data, interpolated & zero of one-mode force Eq.~\eqref{eq:oneModeForce} & zero of two-mode force Eq.~\eqref{eq:F_xc} & $dx_n$, Fig.~\ref{fig:bfig2}\\
\hline
$1$ & $2.6847$ & $2.6070$ & $2.5675$ & $2.6845$\\
\hline
$2$ & $4.6597$ & $4.6925$ & $4.6655$ & $4.6590$\\
\hline
$3$ & $6.7643$ & $6.7853$ & $6.7676$ & $6.7640$\\
\hline
$4$ & $8.8592$ & $8.8709$ & $8.8612$ & $8.8593$\\
\hline
$5$ & $10.9535$ & $10.9637$ & $10.9593$ & $10.9532$\\
\hline
$6$ & $13.0451$ & $13.0492$ & $13.0486$ & --\\
\hline
$7$ & $15.1345$ & $15.1420$ & $15.1427$ & --\\
\hline
$8$ & $17.2220$ & $17.2275$ & $17.2277$ & --\\
\hline
\end{tabular}
\captionsetup{justification=raggedright}
\caption{{Separations $\Delta x=2x_c$ at which the force between two solitons vanishes for $\Delta=20$, $S=6$, computed both as a one-mode force approximation and a two-mode force approximation, and compared with the zeros of the acceleration data (using cubic spline interpolation) and with the two-soliton equilibria of Fig.~\ref{fig:bfig2}. 
}}
\label{tab:force_zeros}
\end{table}

Equipped with the solitonic molecule as the central building block, we show in Fig.~\ref{fig:bfig5} how to ``augment'' these solitonic pairs into soliton triplets. These triplets can either have equal distances at spacings $dx_1$ (as in Figs~\ref{fig:bfig5}(a) and (b), resulting in instability) or $dx_2$ (as in Figs~\ref{fig:bfig5}(e) and (f), resulting in stability), but can also ``mix and match'' distances of different types, e.g., an unstable $dx_1$ with a stable $dx_2$ resulting in instability (Figs~\ref{fig:bfig5}(c) and (d)) or of a stable $dx_2$ with an unstable $dx_3$ (Figs~\ref{fig:bfig5}(g) and (h)) resulting again in instability. Our key argument here is that a fundamental understanding of the stability properties of the single pair, can be extended to an understanding of all types of more complex generalizations thereof. 

A more elaborate example can be found in Fig.~\ref{fig:bfig6} where quadruplets of cavity soliton pulses have been found using our fixed point method and their stability is examined. All distances being $dx_1$ (Figs~\ref{fig:bfig6}(a) and (b)) supplies the configuration with $3$ real-valued unstable eigenpairs (one positive, one negative for each pair). On the flip side, all the distances being $dx_2$ (Figs~\ref{fig:bfig6}(c) and (d)) renders all eigenvalues associated with relative motion dynamically stable (all eigenvalues have non-positive real part). The case with spacings $dx_1$, $dx_2$ and $dx_3$ (Figs~\ref{fig:bfig6}(e) and (f)) has two real eigenpairs with one stable and one unstable eigenvalue (one pair where the unstable eigenvalue is large and one where the unstable eigenvalue is small), while that with $dx_2$, $dx_2$ and $dx_3$ (Figs~\ref{fig:bfig6}(g) and (h)) has just one unstable real-valued pair. More generally, this suggests that an understanding of the fundamental building blocks can be suitably extended to arbitrary configurations and used to infer their respective stability, based on the distances between the cavity soliton ``ingredients'', as explained above.

\begin{figure}[h]
\begin{center}
\begin{subfigure}[t]{0.23\textwidth}
\centering\includegraphics[width=\linewidth]
{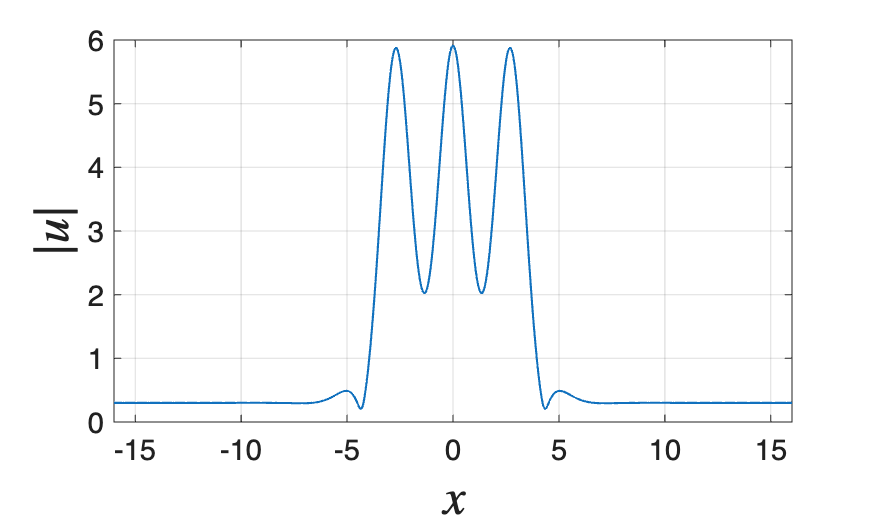}
\caption{$dx_1,dx_1$}
\end{subfigure}
\begin{subfigure}[t]{0.23\textwidth}
\centering\includegraphics[width=\linewidth]
{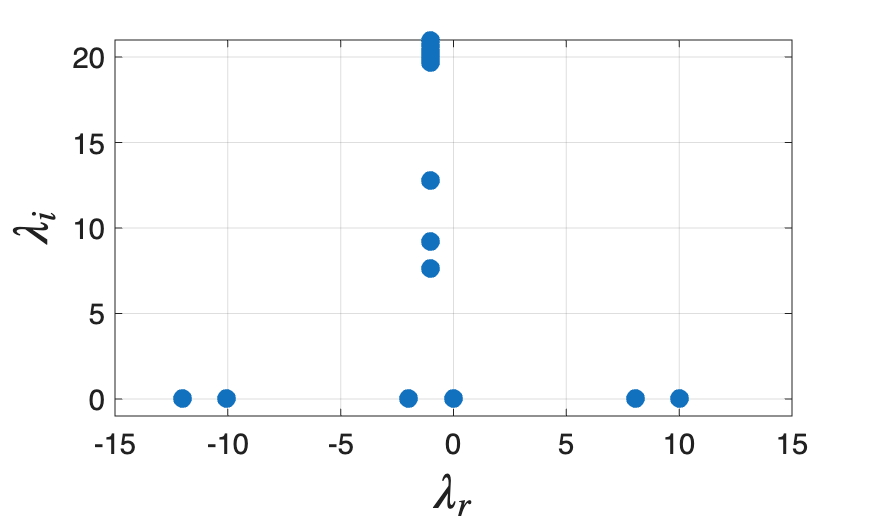}
\caption{$dx_1,dx_1$ - spectrum}
\end{subfigure}
\begin{subfigure}[t]{0.23\textwidth}
\centering\includegraphics[width=\linewidth]
{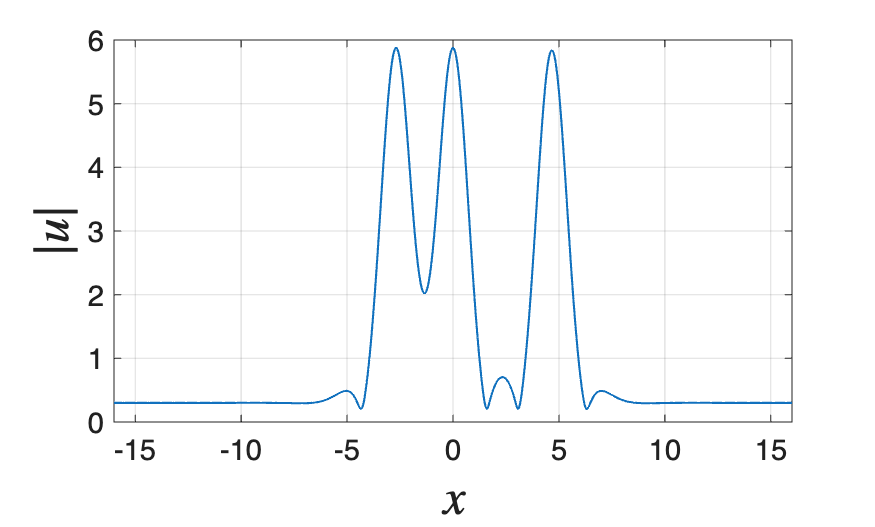}
\caption{$dx_1,dx_2$}
\end{subfigure}
\begin{subfigure}[t]{0.23\textwidth}
\centering\includegraphics[width=\linewidth]
{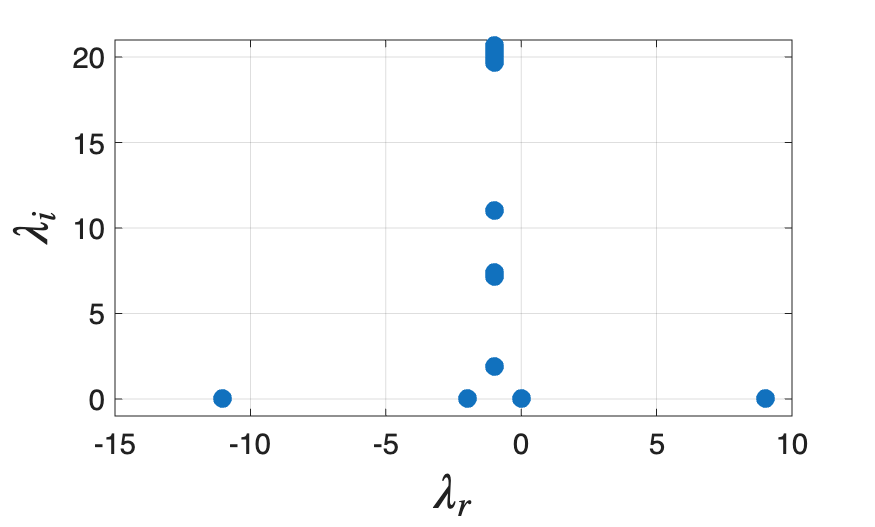}
\caption{$dx_1,dx_2$ - spectrum}
\end{subfigure}
\end{center}
\begin{center}
\begin{subfigure}[t]{0.23\textwidth}
\centering\includegraphics[width=\linewidth]
{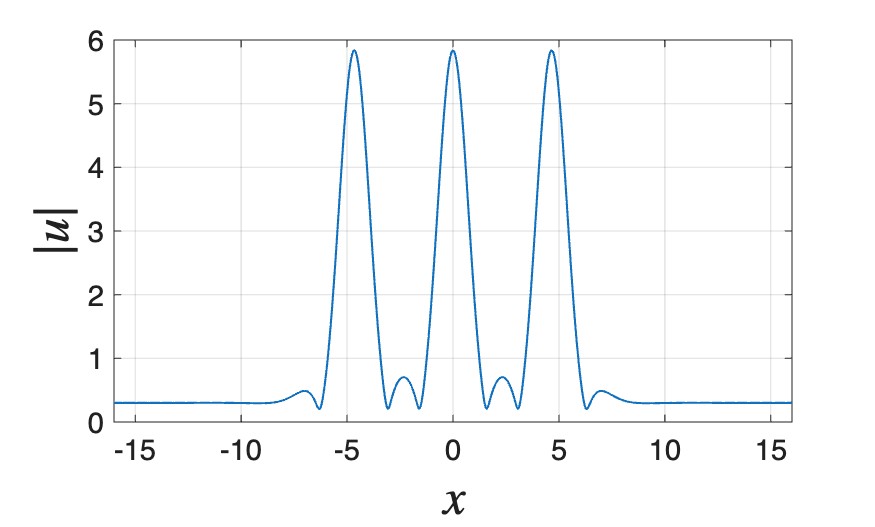}
\caption{$dx_2,dx_2$}
\end{subfigure}
\begin{subfigure}[t]{0.23\textwidth}
\centering\includegraphics[width=\linewidth]
{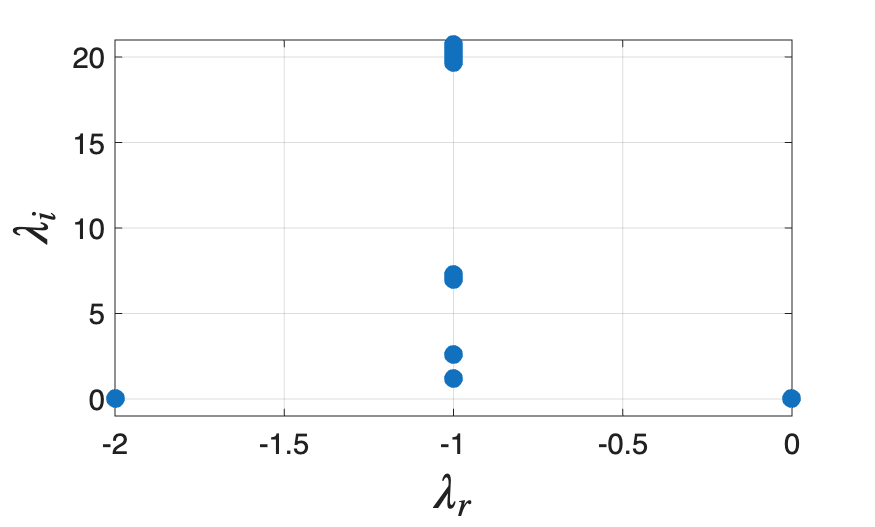}
\caption{$dx_2,dx_2$ - spectrum}
\end{subfigure}
\begin{subfigure}[t]{0.23\textwidth}
\centering\includegraphics[width=\linewidth]
{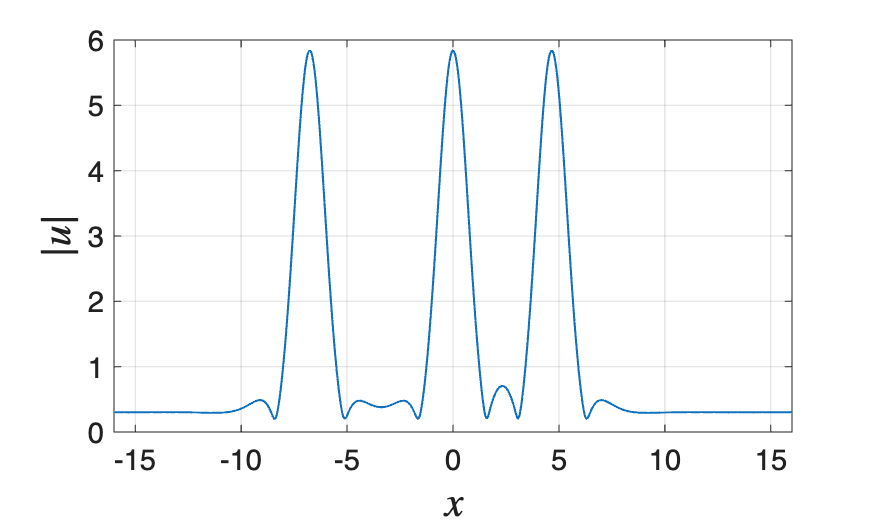}
\caption{$dx_3,dx_2$}
\end{subfigure}
\begin{subfigure}[t]{0.23\textwidth}
\centering\includegraphics[width=\linewidth]
{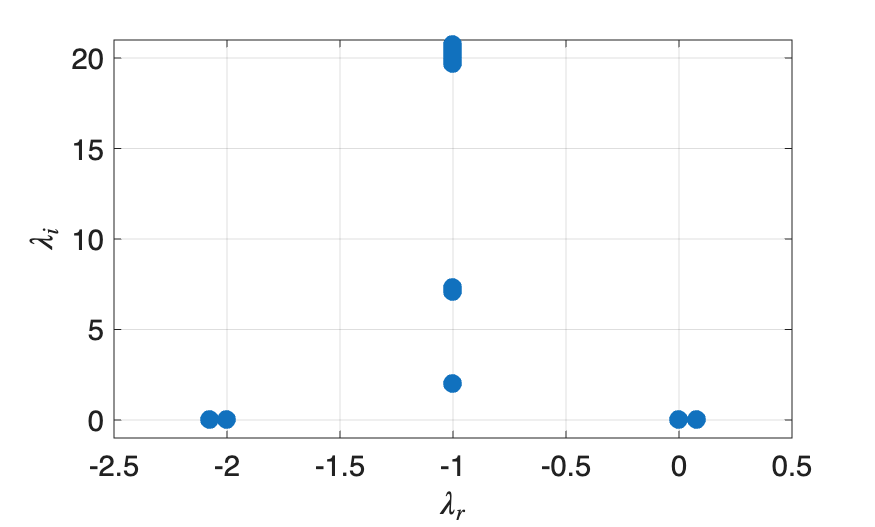}
\caption{$dx_3,dx_2$ - spectrum}
\end{subfigure}
\end{center}
\captionsetup{justification=raggedright}
\caption{Several three-soliton configurations with different spacing sizes, 
and with associated spectral plots. Individual captions refer to the spacing sizes for each configuration.} 
\label{fig:bfig5}
\end{figure}

\begin{figure}[h]
\begin{center}
\begin{subfigure}[t]{0.23\textwidth}
\centering\includegraphics[width=\linewidth]{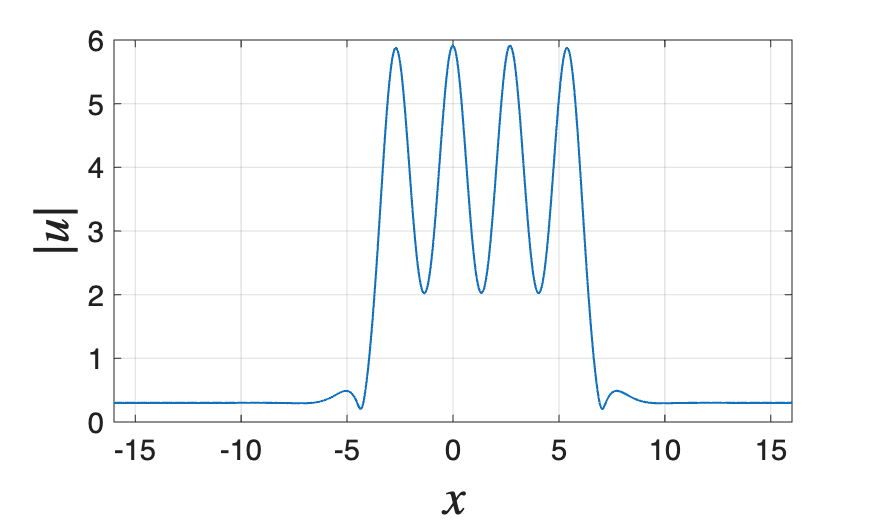}
\caption{$dx_1,dx_1,dx_1$}
\end{subfigure}
\begin{subfigure}[t]{0.23\textwidth}
\centering\includegraphics[width=\linewidth]{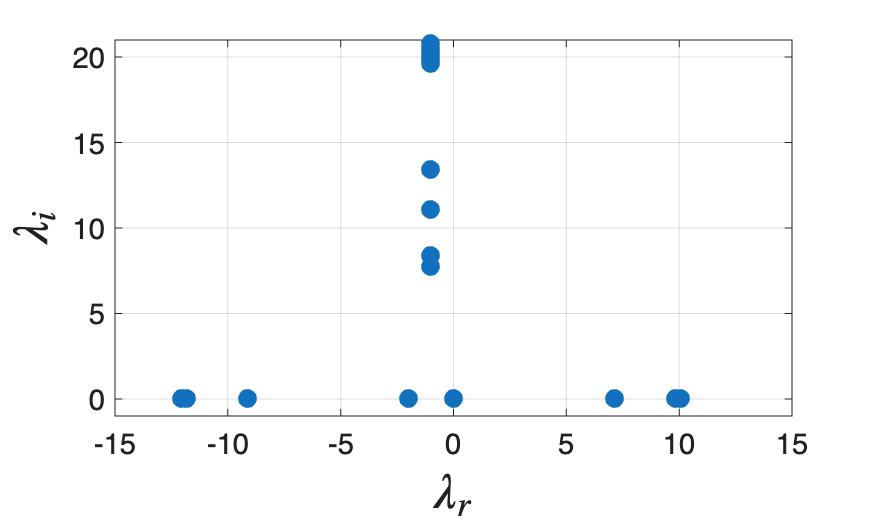}
\caption{$dx_1,dx_1,dx_1$ - spectrum}
\end{subfigure}
\begin{subfigure}[t]{0.23\textwidth}
\centering\includegraphics[width=\linewidth]{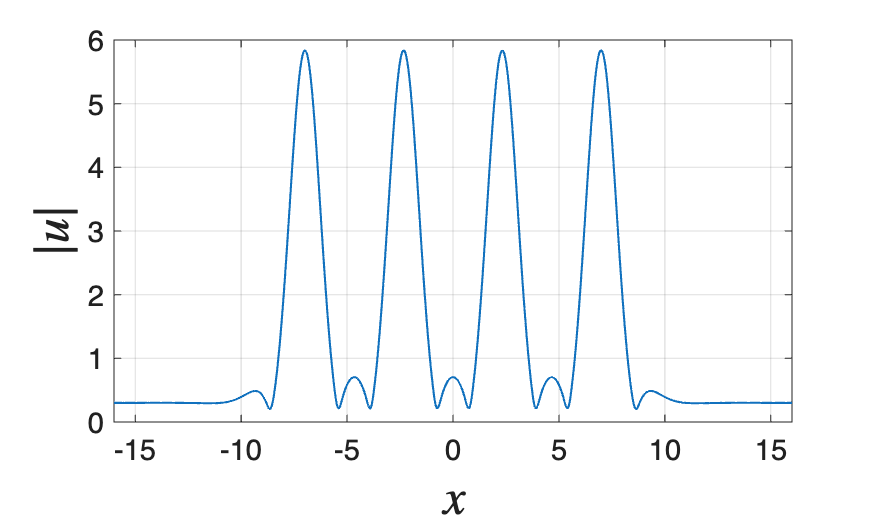}
\caption{$dx_2,dx_2,dx_2$}
\end{subfigure}
\begin{subfigure}[t]{0.23\textwidth}
\centering\includegraphics[width=\linewidth]{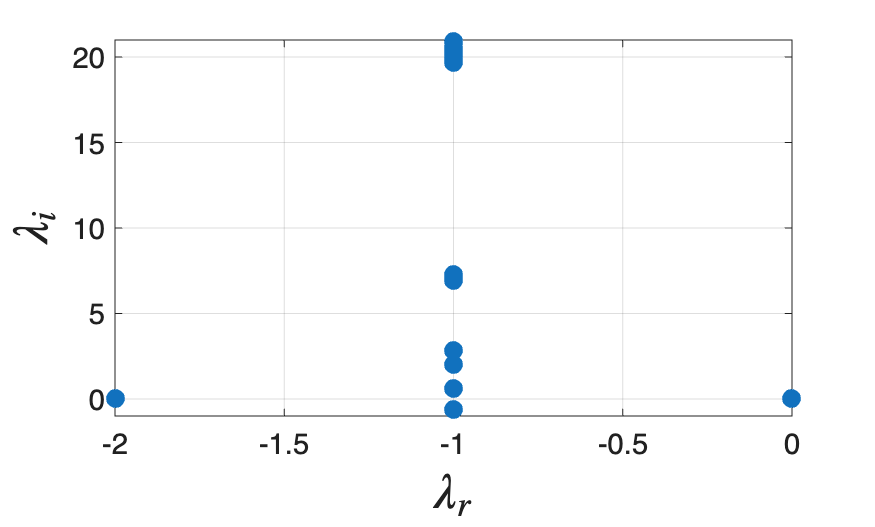}
\caption{$dx_2,dx_2,dx_2$ - spectrum}
\end{subfigure}
\end{center}
\begin{center}
\begin{subfigure}[t]{0.23\textwidth}
\centering\includegraphics[width=\linewidth]{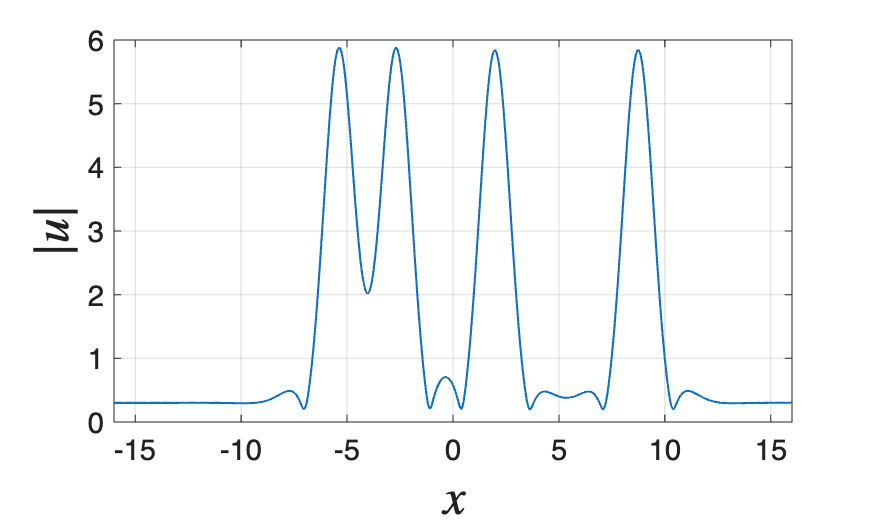}
\caption{$dx_1,dx_2,dx_3$}
\end{subfigure}
\begin{subfigure}[t]{0.23\textwidth}
\centering\includegraphics[width=\linewidth]{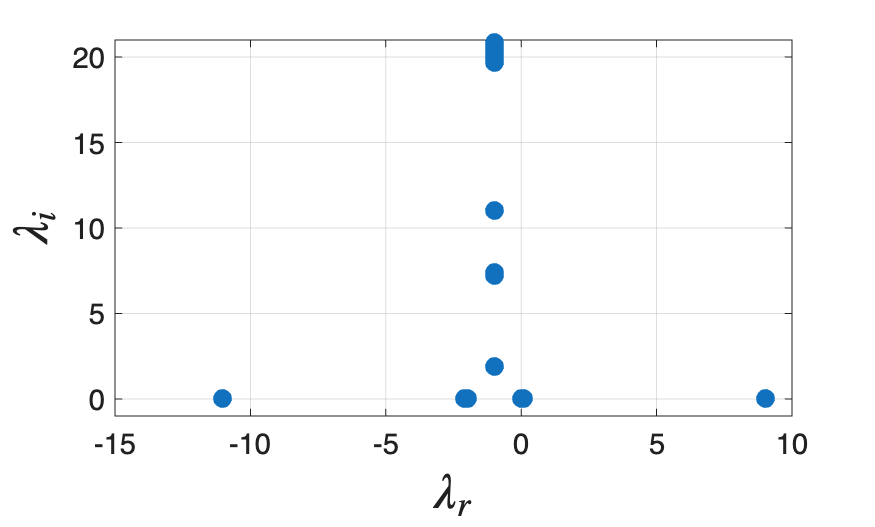}
\caption{$dx_1,dx_2,dx_3$ - spectrum}
\end{subfigure}
\begin{subfigure}[t]{0.23\textwidth}
\centering\includegraphics[width=\linewidth]{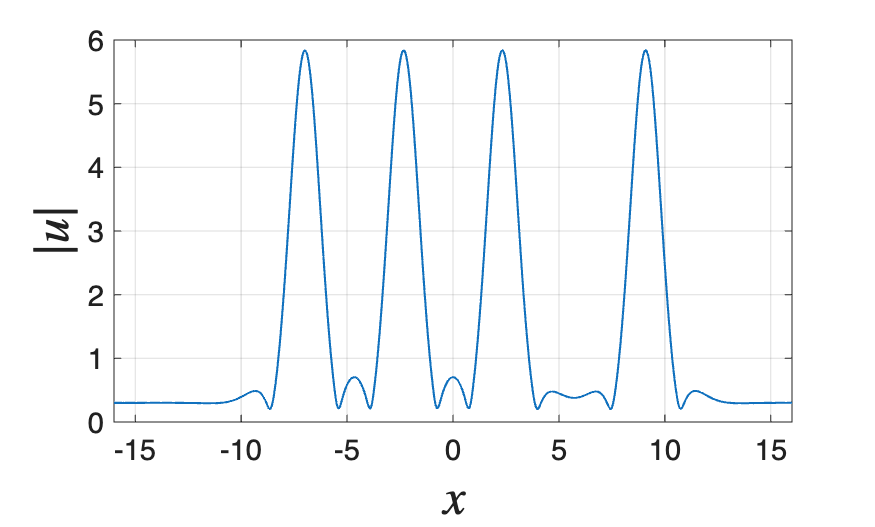}
\caption{$dx_2,dx_2,dx_3$}
\end{subfigure}
\begin{subfigure}[t]{0.23\textwidth}
\centering\includegraphics[width=\linewidth]{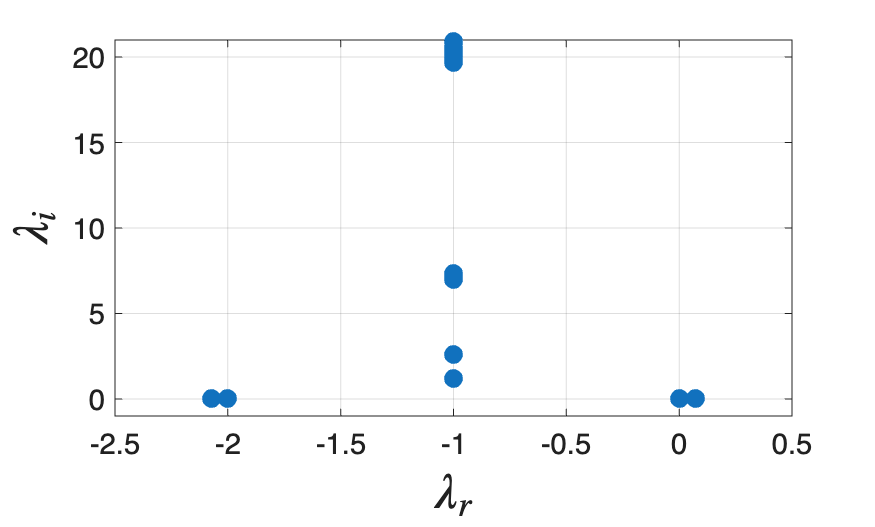}
\caption{$dx_2,dx_2,dx_3$ - spectrum}
\end{subfigure}
\end{center}
\captionsetup{justification=raggedright}
\caption{Several four-soliton configurations with three spacing sizes, and with associated spectral plots. Individual captions refer to the spacing sizes for each
configuration.}
\label{fig:bfig6}
\end{figure}

\subsection{Direct Numerical Simulations}

We now turn to some prototypical dynamical runs reflecting the evolutionary dynamics of the multisoliton states. Figure~\ref{fig:bfig7} represents an example of two-soliton dynamics in the vicinity of the smallest equilibrium distance. This, as highlighted in Section~\ref{sec:existence}, represents a saddle point of the system dynamics which accordingly is sensitively dependent on the choice of initial conditions. Indeed, in Fig.~\ref{fig:bfig7} we show two dynamical runs. In the first of these (Fig.~\ref{fig:bfig7}(a)) the initial condition is a soliton molecule calculated using Matlab's `fsolve' command. Since the spacing of the solitary waves is $dx_1$ this molecule is unstable (Fig.~\ref{bfig3}(a)). In the second (Fig.~\ref{fig:bfig7}(b)) we use a Gaussian approximation of the same state, which is proximal but not identical to the former. Indeed, we see that this subtle difference between the two leads the former state to yield solitary waves that converge toward each other, eventually ``extinguishing'' one another. On the other hand, the latter initial condition starts ``on the other side'' of the saddle, with a separation slightly larger than that of the equilibrium. The pulses then repel, overshoot the stable separation $dx_2$ and approach, without reaching, the unstable separation $dx_3$, before returning and settling at $dx_2$, the lowest stable state. 
  This overshoot is expected from the damped
  Newtonian law~(\ref{eq:eom}): the relative mode at $dx_2$ is underdamped,
  $\lambda\approx-1\pm1.70i$. 
\begin{figure}[h]
\begin{center}
\begin{subfigure}[t]{0.4\textwidth}
\centering\includegraphics[width=\linewidth]{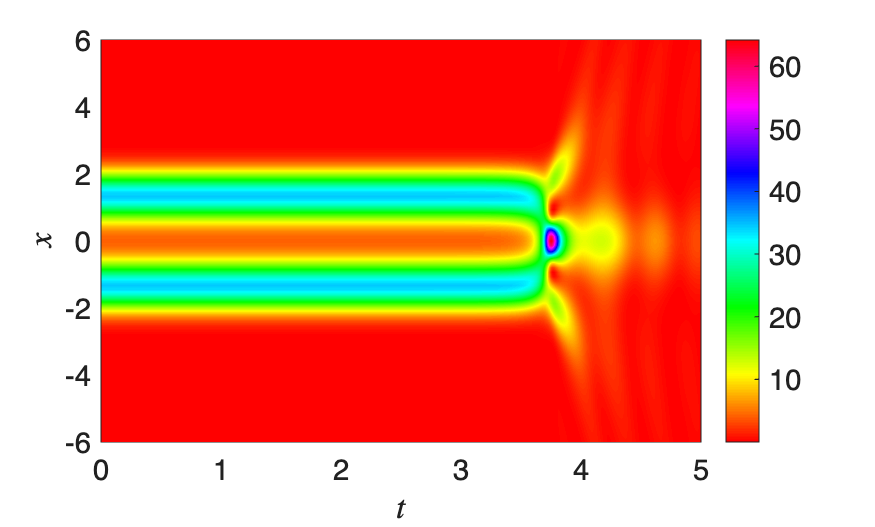}
\caption{Converged steady state used as initial condition.}
\end{subfigure}
\begin{subfigure}[t]{0.4\textwidth}
\centering\includegraphics[width=\linewidth]{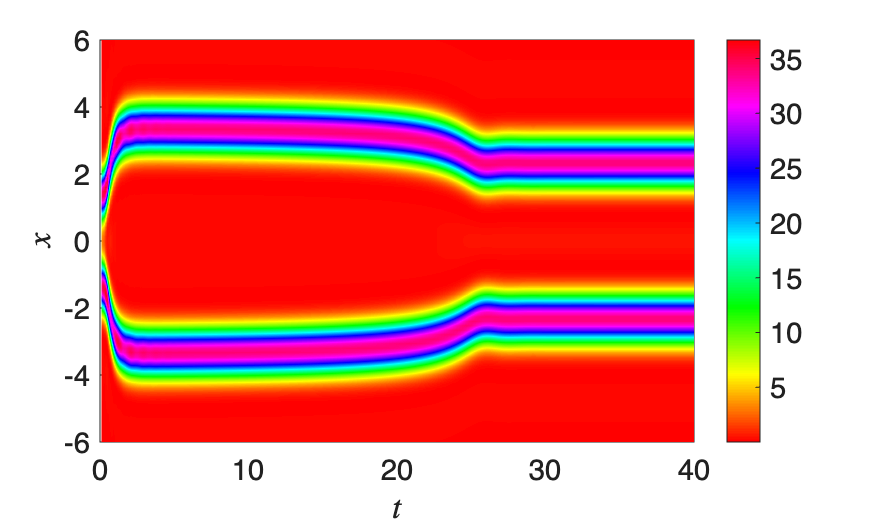}
\caption{Two-Gaussian approximation used as initial condition.}
\end{subfigure}
\end{center}
\captionsetup{justification=raggedright}
\caption{Dynamic runs for $2$ solitons with $dx_1$ spacing. (a) is initialized with a steady state where the solitons are slightly closer than $dx_1$, whereas (b) is initialized with a sum of Gaussians added to the constant background that approximately match the steady states but with a distance initially
slightly larger than $dx_1$. In (a) the unstable solitons annihilate each other. In (b) the solitons appear to be converging to a spacing of $dx_3$ (unstable) at first, but eventually converge to a spacing of $dx_2$ (stable). }
\label{fig:bfig7}
\end{figure}

A similarly intriguing example can be found
in Fig.~\ref{fig:bfig8} which involves $3$ cavity solitons at an equilibrium with one spacing of $dx_1$ and one of $dx_2$ (this is the same initial condition as in Fig.~\ref{fig:bfig5}(c) and (d)). As analyzed in Section~\ref{sec:existence}, while a distance of $dx_2$ is robust, that of $dx_1$ is not, also reflected in the eigenmode of $\lambda_r>0$ in Fig.~\ref{fig:bfig8}(b). Accordingly, from Fig.~\ref{fig:bfig8}(a) we see that the two more proximal pulses end up separating and, in turn, the middle pulse ``pushes'' the topmost one away. Eventually, all $3$ pulses settle at distances of $dx_2$ from their nearest neighbor, a configuration that as we showcased in the previous subsection ---and more specifically in Fig.~\ref{fig:bfig5}(e) and (f) --- is spectrally stable and hence is preserved in the subsequent evolution of the system.

\begin{figure}[h]
\begin{center}
\begin{subfigure}[t]{0.4\textwidth}
\centering\includegraphics[width=\linewidth]{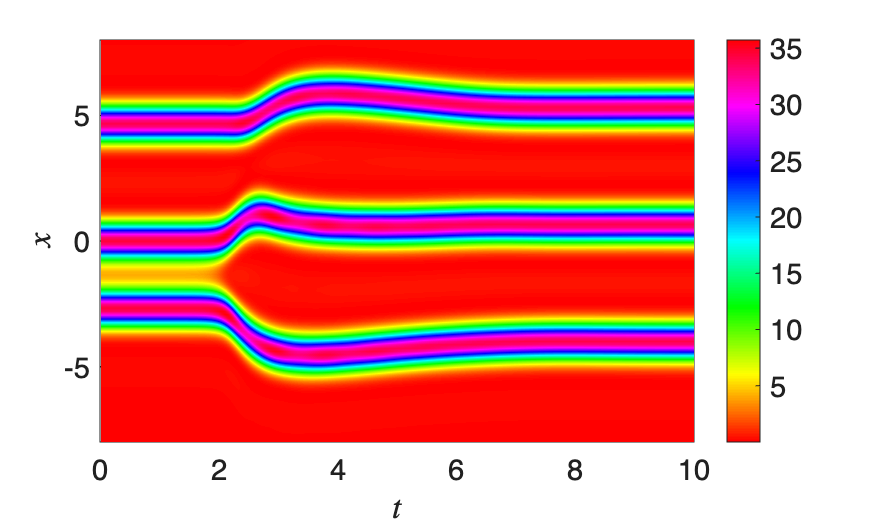}
\caption{Surface plot.}
\end{subfigure}
\begin{subfigure}[t]{0.4\textwidth}
\centering\includegraphics[width=\linewidth]{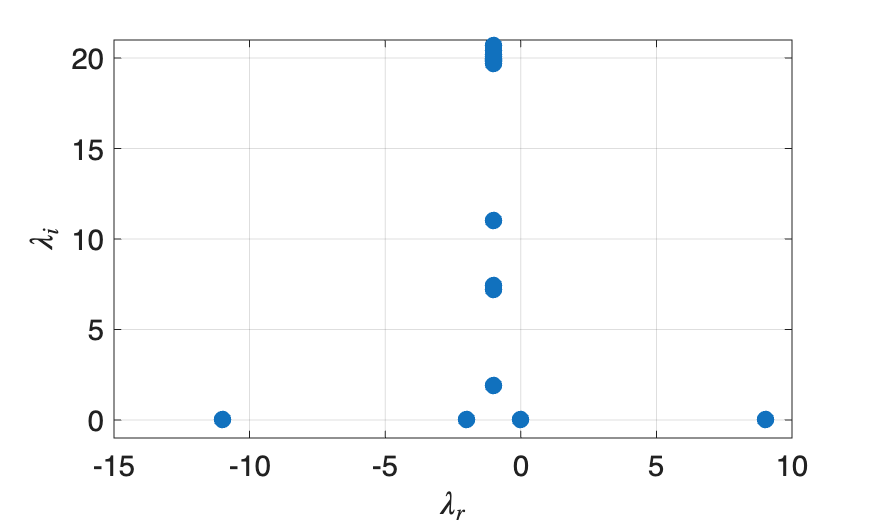}
\caption{Spectral plot for initial condition.}
\end{subfigure}
\end{center}
\captionsetup{justification=raggedright}
\caption{Three soliton configuration starting with spacings of $dx_1$ and $dx_2$ converging towards spacing of two $dx_2$'s (panel (a)). 
The initial condition is a converged,
yet unstable steady state as is shown in panel (b).}
\label{fig:bfig8}
\end{figure}

{Finally, in Fig.~\ref{fig:bfig9} we present a multitude of examples of evolution dynamics, using a sum of 17 Gaussian approximations to a single soliton (added to the constant background) all spaced by the smallest spacing $dx_1$. More specifically, we select a sum of $17$ waveforms with both real and imaginary parts of the form $ae^{-(x-p)^2/s^2}$ (added to the constant background) for fixed $s$, with the $p$ values chosen so as to make all adjacent spacings equal to $dx_1$. 
Moreover, the real part and imaginary part values of $a$ are chosen so as to closely approximate those of a single soliton, {as explained in subsection \ref{sec:numMethods}}. With those initial conditions we then evolve Eq.~(\ref{eq:lle}).}

Each panel represents a different $s$ value (a measure of the width). This showcases that the multipulse profiles analyzed here are not specialized examples of ``niche'' solutions of the system, but rather are the prototypical ``quanta'' of waveforms emerging spontaneously out of generic initial conditions such as the sum of Gaussians considered herein. Remarkably, we observe that for all values of $s$ an initial ``turbulent'' stage ensues, prior to the dynamics settling to an equilibrium configuration which drastically varies with $s$. More concretely, $s=0.5$, the lowest value used (Fig.~\ref{fig:bfig9}(a)) leads ultimately to extinction, while the next value over (at $s=0.7$ in Fig.~\ref{fig:bfig9}(b)) features a similar transient but eventually preserves the two outermost pulses which are so distant that they interact minimally. When $s=0.75$ (Fig.~\ref{fig:bfig9}(c)), we observe that a regular lattice of distances $dx_2$ between the constituent pulses forms, and a similar phenomenology, although for a smaller number of pulses, is found to arise for $s=1.5$ (Fig.~\ref{fig:bfig9}(f)). In between, for values of $s=1$ and $s=1.25$, portions of crystalline patterns form (of distances $dx_2$ within them but with larger distances between them; see Figs~\ref{fig:bfig9}(d) and (e)). As one may expect from our fundamental building block analysis above, all the final configurations arising are ones that our prior analysis identifies as spectrally stable ones. While the transient (and turbulent-looking) nature of the intermediate dynamics does not permit us to a priori predict which configuration results from an initial condition, our analysis enables an expectation on the stability (and the spectral details thereof) of the asymptotic configuration.

\begin{figure}[h]
\centering
\begin{subfigure}[t]{0.32\textwidth}
\centering\includegraphics[width=\linewidth]{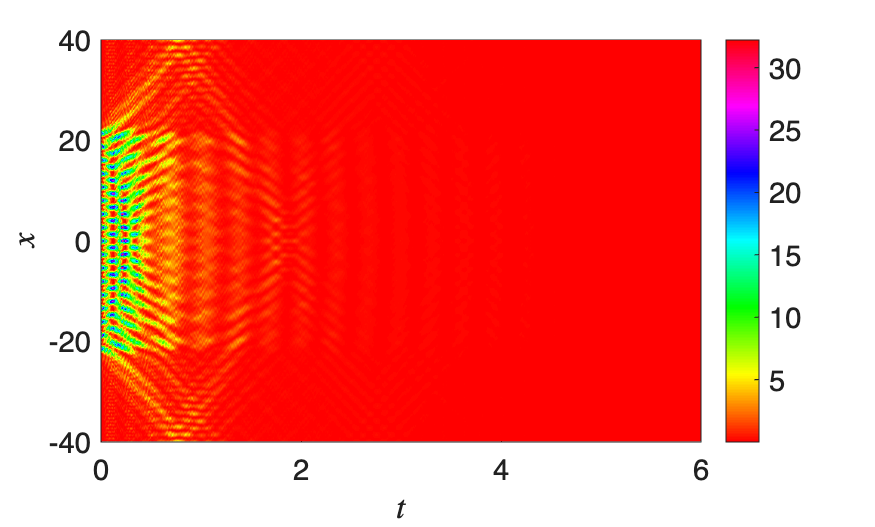}
\caption{$s=0.5$}
\end{subfigure}\hfill
\begin{subfigure}[t]{0.32\textwidth}
\centering\includegraphics[width=\linewidth]{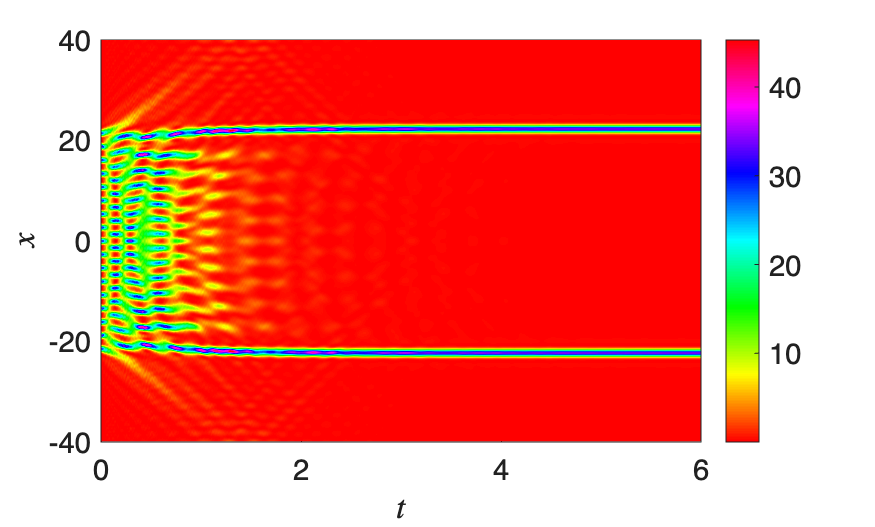}
\caption{$s=0.7$}
\end{subfigure}
\begin{subfigure}[t]{0.32\textwidth}
\centering\includegraphics[width=\linewidth]{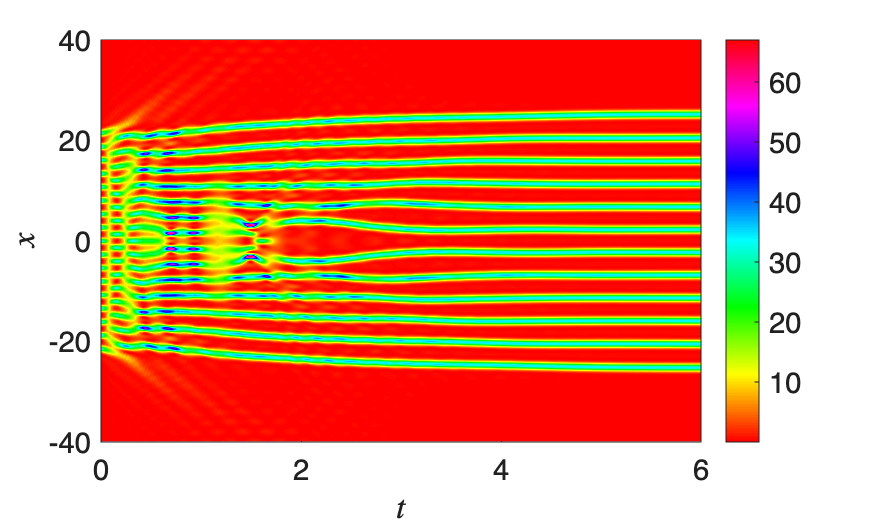}
\caption{$s=0.75$}
\end{subfigure}

\vspace{0.5em}

\begin{subfigure}[t]{0.32\textwidth}
\centering\includegraphics[width=\linewidth]{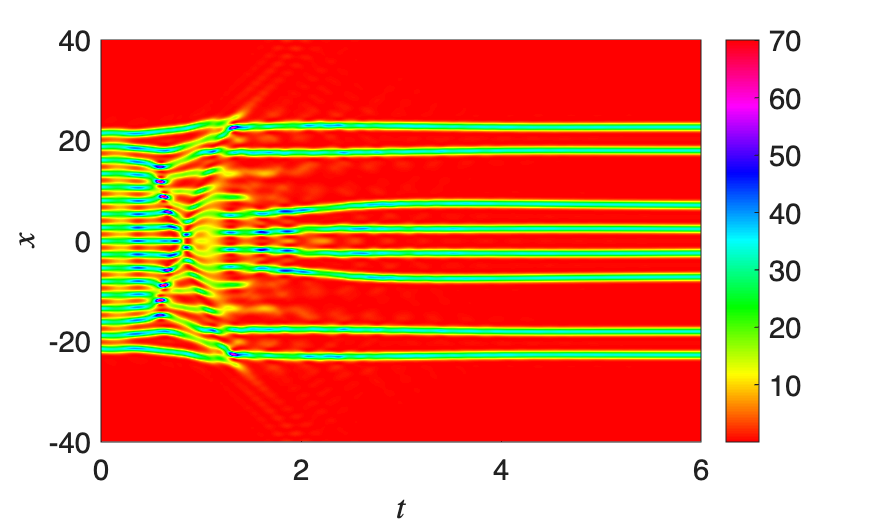}
\caption{$s=1$}
\end{subfigure}\hfill
\begin{subfigure}[t]{0.32\textwidth}
\centering\includegraphics[width=\linewidth]{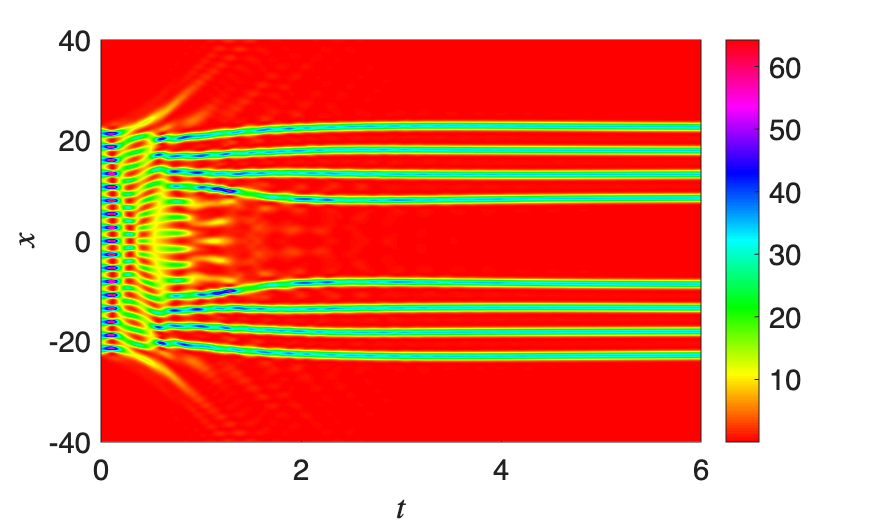}
\caption{$s=1.25$}
\end{subfigure}
\begin{subfigure}[t]{0.32\textwidth}
\centering\includegraphics[width=\linewidth]{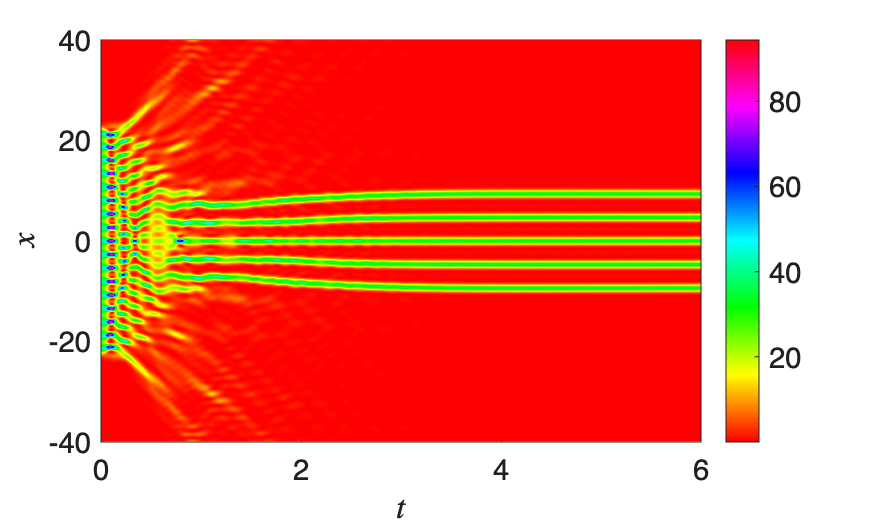}
\caption{$s=1.5$}
\end{subfigure}
\captionsetup{justification=raggedright}
\caption{Configurations bearing numerous (17) initial solitons, with each adjacent pair having spacing equal to $dx_1$ (minimum spacing), and where each panel corresponds to a different Gaussian width. The initial condition consists of a sum of 17 Gaussian terms with each term given by $a e^{-(x-p)^2/s^2}$ added to the constant background, where $s$ is a measure of the width of the Gaussian and $p$ the location.
The $6$ different examples correspond to $6$ distinct values of the width $s$, as indicated in the respective panels.}
\label{fig:bfig9}
\end{figure}

\section{Discussion, Conclusions \& Future Challenges}

In the present work we have focused on the examination of single- and multi-pulse states of the quartic Lugiato-Lefever equation from an effective particle perspective. We revisited the single pulse of the damped-driven LLE dynamics, examining how one can understand and characterize the relevant spatial tail. Here, already an important difference from the conservative quartic case has arisen since the latter generically featured a quartet of complex eigenvalues characterizing the spatial decay \cite{Qiang_2024}; on the contrary the dissipative LLE setting generically featured $2$ complex quartets. Aside from the case where their real parts differ significantly (in which case, the effect of the fast decay might be deemed to be negligible), these were both found to contribute toward the spatial decay of the pulse. This, in turn, prompted us to use the tails as a means to quantify the interaction between two adjacent pulses. Indeed, the interaction force is mediated through the tail. To compute this force we have both used tools that are analytical, such as a damped-driven analog of the well-established Manton method~\cite{Manton:1979kf}, as well as numerical, based on the computation of the inter-pulse acceleration. This has led us to identify isolated distances at which the force vanishes and using these to initialize a fixed point iteration solver, we obtained stationary solitonic molecules of the {quartic} LLE model. These fixed points are ultimately a consequence of the oscillations (see Eqs~\eqref{eq:tail_1} and \eqref{eq:tail_2}) exhibited by the tails. We presented a systematic characterization not only of the molecular states but also of their spectral stability and its alternation between stable and unstable configurations. {Here, too, a significant deviation from the multi-pulse conservative case considered in~\cite{PARKER2021132890} was identified. In particular, in the latter setting {\it all} the multi-pulse solutions were identified to be unstable. This instability alternates in its cause between translational modes (saddle points of the relative position landscape of the pulses, leading them to move to stable nodes) and symmetry-breaking modes (causing the pulses to acquire unequal amplitudes). In the present setting, the LLE-dissipative perturbations cause the latter destabilization to disappear, enabling the destabilization of pulse pairs only through translational, out-of-phase motions. Accordingly, the identified soliton molecules alternate between unstable and stable configurations herein. A somewhat similar picture was painted in a different manner (as a bifurcation problem for an optical cavity, with the length of the cavity being variable) in the work of~\cite{HETZEL2025134829} that focused on the finite cavity problem of a given length, rather than the large/infinite domain problem considered herein. Moreover, in the present work we leveraged our knowledge for the two-pulse states} to build larger blocks of three-and four-pulse states, including ones that could be spectrally stable (if the elemental two-pulse constituents thereof are stable). Lastly, we used dynamical simulations with different types of initial data (both Gaussian ones and unstable multi-pulse ones) to showcase the spontaneous emergence of the types of stable configurations explored through different types of initializations within the initial value problem of the LLE.

Naturally, there exist numerous possible extensions of the presently developed understanding toward future work. 
On the one hand, in our computations we utilized a consistent mass notion
associated with the solitonic bound states that it would be of particular
interest to analytically calculate from first principles.
Furthermore, for the quartic problem one can generalize the pairwise interactions that we developed toward an interacting particle system (IPS) and to subsequently use this IPS to explore the asymptotic states of the system and the dynamical transitions between them along the path of the recent work of~\cite{Silvestri:25,Panda_2026}. In another vein of efforts, one can move beyond the quartic problem, extending considerations to the LLE variant of the sextic, octic, etc. problems \cite{Runge_2021}. There, too, the considerations presented herein should naturally generalize, upon examination of the modifications of the pulse tails. This could be used to build a similar understanding in those problems. Even more challenging avenues could be to generalize the considerations herein to fractional derivatives \cite{Hoang_2025} and to higher spatial dimensions. Efforts along these directions are currently in progress and will be reported in future publications.

\section{Funding}

C.M.d.S., A.F.J.R., C.S. and C.J.L. are supported by the Australian Research Council (ARC) grants CE230100006 DE220100509, DP230102200 and DP240101666 funded by the Australian Government.
This material is partially based upon work supported by the U.S. National Science Foundation under the award PHY-2408988 (PGK). This research was partly conducted while P.G.K. was 
visiting the Okinawa Institute of Science and
Technology (OIST) through the Theoretical Sciences Visiting Program (TSVP)
and the Sydney Mathematical Research Institute (SMRI) under an SMRI Visiting
Fellowship. 
This work was also supported by the Simons Foundation
[SFI-MPS-SFM-00011048, P.G.K.].

\bibliographystyle{unsrt}
\bibliography{interaction_refs}

\appendix

\section*{Appendix A: Tail eigenvalues for a general dispersive derivative}
\label{sec:general_k}

In the main text, the spatial eigenvalues governing the oscillatory-decaying tails of localized structures were derived for the quartic dispersion term. Here we generalize the calculation to the case where the dispersive contribution takes the form
\begin{equation}
\label{disp_cont}
\sigma\, i^{\kappa+1}\partial_x^{\kappa}u,
\end{equation}
with integer $\kappa \geq 2$. Such higher-order derivatives arise naturally in asymptotic reductions of optical systems, in generalized Lugiato--Lefever models, and in effective envelope equations with engineered 
dispersion~\cite{Silvestri:25}.

We consider the steady-state problem linearized about a homogeneous background $u_0=\rho e^{i\phi}$, and write the perturbation as $u=u_0+\eta$. Retaining linear terms yields the coupled system
\begin{equation}
\label{coupled}
\sigma i^{\kappa+1}\eta^{(\kappa)} + (-1-i\Delta+i2\rho^2)\eta + iu_0^2\eta^* = 0,
\end{equation}
together with its complex conjugate. Seeking again 
exponential solutions in the form explained in the main text
leads to an algebraic system for $\lambda$:
{\begin{equation}
  \begin{aligned}
  \left(\sigma i^{\kappa}\lambda^{\kappa}+\alpha+i\right)A+u_0^{2}B&=0,\\
  u_0^{*2}A+\left(\sigma(-i)^{\kappa}\lambda^{\kappa}+\alpha-i\right)B&=0,
  \end{aligned}
  \label{eq:app_system}
  \end{equation}

where $\alpha=2\rho^2-\Delta$. Requiring a vanishing determinant yields a
  quadratic equation for $\lambda^\kappa$,}
\begin{equation}
(\lambda^\kappa)^2 + B_\kappa(\alpha)\lambda^\kappa
+ \left(3\rho^4 - 4\Delta\rho^2 + \Delta^2 + 1\right)=0,
\label{eq:general_k_quadratic}
\end{equation}
where 
the coefficient $B_\kappa$ depends on the value of $\kappa$ through the phase factor $i^{\kappa+1}$.
More specifically, for even $\kappa$, one finds
\begin{equation}
B_\kappa = 2\sigma (-1)^{\kappa/2}\alpha,
\end{equation}
while for odd $\kappa$,
\begin{equation}
B_\kappa = -2\sigma (-1)^{(\kappa+1)/2}.
\end{equation}
In both cases the coefficients of \eqref{eq:general_k_quadratic} are real, so the two roots for $\lambda^\kappa$ are either real or form a complex-conjugate pair.

Each root of \eqref{eq:general_k_quadratic} generates $\kappa$ spatial eigenvalues $\lambda$ via the $\kappa$th roots. {Since the $\kappa$th roots of a non-real $\lambda^\kappa$ are all complex,
  and for $\kappa\ge3$ at most two of the roots of a real $\lambda^\kappa$
  are real, the decaying tails are generically oscillatory; the
  asymptotic decay is set by the roots with negative real part closest to
  the imaginary axis. A localized tail requires that no root lies on the
  imaginary axis.}
For $\kappa=4$, Eqs.~(\ref{disp_cont})--(\ref{coupled}) give
  $\lambda^4=-\sigma\alpha\pm i\sqrt{1-\rho^4}$, which coincides with
  Eq.~(\ref{eq:lambda4}) of the main text (see also~~\cite{Parra-Rivas:22}).

\section*{Appendix B: Two-mode expression for the Force}

Recall that we denote the two modes (as evaluated at $x_c$) $\eta_j(x_c)=A_je^{\lambda_jx_c}+B_j^\ast e^{\lambda_j^\ast x_c}$.
Keeping both modes, with $e^{\lambda_1x_c}=e^{-rx_c}e^{ikx_c}$, the tail at the midpoint is $\eta(x_c)=\eta_1(x_c)+\eta_2(x_c)$. Each mode provides a contribution 
to the boundary terms of the form~\eqref{eq:bterm_slow}, and the products of the two modes add
\begin{equation}
-8|u_0|^2\Re\big(\eta_1\eta_2^\ast\big)-4\Re\big(u_0^{\ast2}\eta_1\eta_2\big)
=e^{-(r+k)x_c}\Big\{-4\Re\Big[\mathcal{W}_-\,e^{-i(r-k)x_c}\Big]-4\Re\Big[\mathcal{W}_+\,e^{i(r+k)x_c}\Big]\Big\},
\label{eq:bterm_cross}
\end{equation}
with $\mathcal{W}_-=u_0^{\ast2}A_1A_2+u_0^2B_1B_2+2|u_0|^2\big(A_1B_2+A_2B_1\big)$ and $\mathcal{W}_+=2|u_0|^2\big(A_1A_2^\ast+B_1B_2^\ast\big)$; the remaining terms $u_0^{\ast2}A_1B_2^\ast+u_0^2A_2^\ast B_1$ cancel by Eq.~\eqref{eq:eta_exp}, as the constant in Eq.~\eqref{eq:bterm_slow} does. The integral term~\eqref{eq:intterm_Z} is linear in the tail and contains no products of the two modes. Adding the $j=1$ integral term, $-2e^{-2rx_c}\Re\big[Z_1e^{2ikx_c}\big]$, Eq.~\eqref{eq:F_xc} takes the form
\begin{equation}
\begin{aligned}
F={}&e^{-2kx_c}\Big[\mathcal{A}_0^{(2)}+\mathcal{A}_2^{(2)}\cos\big(2rx_c+\varphi_2\big)\Big]
+e^{-2rx_c}\Big[\mathcal{A}_0^{(1)}+\mathcal{A}_2^{(1)}\cos\big(2kx_c+\varphi_1\big)\Big]\\
&+e^{-(r+k)x_c}\Big[\mathcal{B}_-\cos\big((r-k)x_c+\psi_-\big)+\mathcal{B}_+\cos\big((r+k)x_c+\psi_+\big)\Big]+O\big(e^{-3kx_c}\big),
\end{aligned}
\label{eq:F_both}
\end{equation}
with, for $j=1,2$,
\begin{equation}
\begin{aligned}
\mathcal{A}_0^{(j)}&=-4|u_0|^2\big(|A_j|^2+|B_j|^2\big),\qquad
\mathcal{A}_2^{(j)}=2|\mathcal{Z}_j|,\qquad
\mathcal{Z}_j=Z_j+u_0^{\ast2}A_j^2+u_0^2B_j^2+4|u_0|^2A_jB_j,\\
\varphi_1&=\pi+\arg\mathcal{Z}_1,\qquad \varphi_2=\pi-\arg\mathcal{Z}_2,\\
\mathcal{B}_\pm&=4|\mathcal{W}_\pm|,\qquad \psi_-=\pi-\arg\mathcal{W}_-,\qquad \psi_+=\pi+\arg\mathcal{W}_+ .
\end{aligned}
\label{eq:A0A2_both}
\end{equation}
The $j=2$ terms are those of Eqs.~\eqref{eq:F_slow}--\eqref{eq:A0A2}: $\mathcal{A}_0^{(2)}=\mathcal{A}_0$, $\mathcal{A}_2^{(2)}=\mathcal{A}_2$, $\varphi_2=\varphi$ and $\mathcal{Z}_2=\mathcal{Z}$.

To complete our presentation of the two-mode results, we provide here
the numerical form thereof.
For the case with $\Delta=20$ and $S=6$, we provide here the relevant
constants. 
The fitted tail constants $C_j$ and $\theta_j$ of Eqs.~\eqref{eq:tail_1}--\eqref{eq:tail_2} enter the force of Section~\ref{sec:Manton} through the coefficients of Eq.~\eqref{eq:eta_exp}, $A_1=-0.2471+0.0639\,i$, $B_1=-1.9455-5.2756\,i$, $A_2=0.1047-0.2241\,i$ and $B_2=5.1439+1.8011\,i$, and through the Laplace transforms~\eqref{eq:Ghat}, $\widehat{G}(\lambda_1)=-124.304-408.080\,i$, $\widehat{G}(\lambda_2)=381.232+158.767\,i$, $\widehat{G}(\lambda_1^\ast)=392.076+151.656\,i$ and $\widehat{G}(\lambda_2^\ast)=-132.387-397.477\,i$. With these values, the coefficients~\eqref{eq:A0A2_both} give the two-mode prediction for
the force~\eqref{eq:F_both} as
\begin{equation}
\begin{aligned}
F\simeq{}&e^{-2.9471\,x_c}\big[-10.786+4363.8\cos(3.0221\,x_c+0.9194)\big]\\
&+e^{-3.0221\,x_c}\big[-11.481+4511.5\cos(2.9471\,x_c+0.8413)\big]\\
&+e^{-2.9846\,x_c}\big[11.264\cos(0.03746\,x_c+1.3070)+22.256\cos(2.9846\,x_c+0.8807)\big].
\end{aligned}
\label{eq:F_both_d20}
\end{equation}
For comparison, for $\Delta=3$ and $S=1.7$, for which $r=0.96702$ and $k=0.79512$, the tail fit and the Laplace transforms computed in the same way give $A_1=-0.3408-0.2532\,i$, $B_1=-0.1938-2.2481\,i$, $A_2=0.3183-0.1058\,i$ and $B_2=1.5425+0.8932\,i$, and $\widehat{G}(\lambda_1)=10.3026-20.6881\,i$, $\widehat{G}(\lambda_2)=8.2245+16.5326\,i$, $\widehat{G}(\lambda_1^\ast)=12.7272+16.5652\,i$ and $\widehat{G}(\lambda_2^\ast)=5.1702-19.4445\,i$, and the force
\begin{equation}
\begin{aligned}
F\simeq{}&e^{-1.5902\,x_c}\big[-4.7825+76.585\cos(1.9340\,x_c+1.4675)\big]\\
&+e^{-1.9340\,x_c}\big[-7.6645+102.51\cos(1.5902\,x_c+0.3763)\big]\\
&+e^{-1.7621\,x_c}\big[7.1542\cos(0.1719\,x_c+6.0274)+12.109\cos(1.7621\,x_c+0.9599)\big].
\end{aligned}
\label{eq:F_both_d3}
\end{equation}
A one-mode force equation for the case $\Delta=3$ and $S=1.7$, analogous to Eq.~\eqref{eq:oneModeForce}, is
\begin{equation}
\label{eq:oneModeForce317}
F\simeq e^{-0.79642\,\Delta x}\big[\mathcal{A}_0+\mathcal{A}_2\cos(0.96460\,\Delta x+1.5496)\big]
\end{equation}
with $\mathcal{A}_0=-5.249$ and $\mathcal{A}_2=79.34$.

Equations~\eqref{eq:F_both_d20} and~\eqref{eq:F_both_d3} can be written in terms of $\Delta x$ using $x_c=\Delta x/2$. The separation distances ($dx_i$, $i=1:5$) of the first five steady state two-soliton configurations are found to be $4.2662,6.9949,9.9236,13.0177,16.2426$; those values are shown as (blue
dashed) vertical lines in Fig.~\ref{fig:accel_3_1.7}.

\begin{figure}[h]
\begin{center}
\includegraphics[scale=.9]
{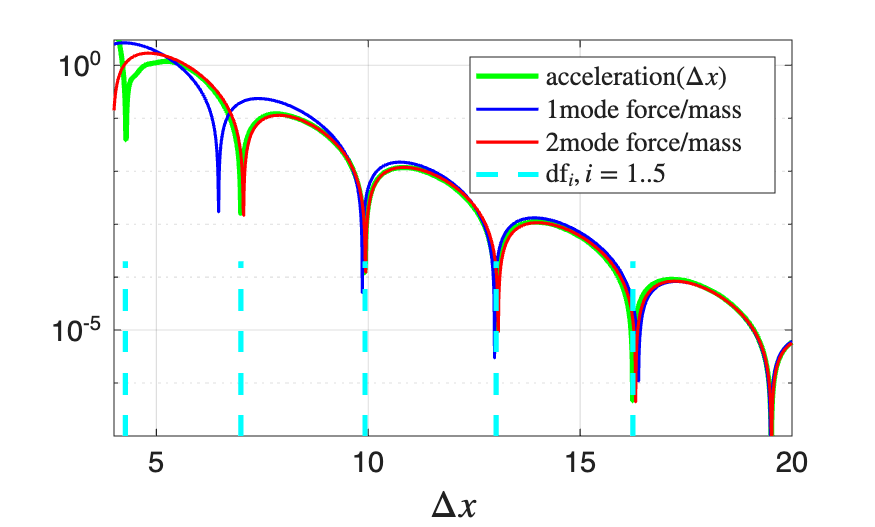}
\end{center}
\captionsetup{justification=raggedright}
\caption{Comparison of acceleration with both a one-mode force approximation and a two-mode force approximation, both divided by the mass ($m=0.75$), for $\Delta=3$ and $S=1.7$. Also included are the $dx_i$ for $i=1..5$. }
\label{fig:accel_3_1.7}
\end{figure}

\end{document}